%% file: main.tex
\documentclass[12pt,nofootinbib,noshowkeys,noshowpacs,longbibliography,prd,
superscriptaddress,tightenlines,floatfix]{revtex4-2}
\usepackage{amsmath,amsfonts,amsthm,amssymb}
\usepackage{graphics,graphicx}
\usepackage{color,xcolor}
\definecolor{darkblue}{RGB}{0,0,196}
\definecolor{darkgreen}{RGB}{0,120,0}

\newcommand{\s}{{\mathfrak{s}}}
\newcommand{\mn}{{\mu\nu}}
\newcommand{\ab}{{\alpha\beta}}
\newcommand{\intp}{{\int_\textbf{p}}}
\newcommand{\ints}{{\int_{s}}}
\usepackage{pifont}

\usepackage[colorlinks=true,linktocpage=true,linkcolor=darkblue,citecolor=red,urlcolor=darkblue]{hyperref}
\usepackage{cleveref}
\usepackage{multirow}

\usepackage[colorlinks=true,linktocpage=true,linkcolor=darkblue,citecolor=red,urlcolor=darkblue]{hyperref}
\usepackage{cleveref}
\usepackage{multirow}
\usepackage{tikz}
\usetikzlibrary{decorations.pathmorphing}

\begin{document}
%%%%%%%%%%%%%%%%%%%%%
%\preprint{}

\title{Spectra of spin correlators in the relaxation time approximation of kinetic theory}
\author{Rajeev Singh}
\email{rsingh@itp.uni-frankfurt.de}
\affiliation{Institut für Theoretische Physik, Goethe University, Max-von-Laue-Straße 1, D-60438 Frankfurt am Main, Germany}
\author{Alexander Soloviev}
\email{alexander.soloviev@fmf.uni-lj.si}
\affiliation{Faculty of Mathematics and Physics, University of Ljubljana, Jadranska ulica 19, SI-1000 Ljubljana, Slovenia}
	\date{\today} 
	%\bigskip
%************************
%************************
\begin{abstract}
We calculate the retarded correlators of the spin current in a massless Boltzmann gas in (3+1)D using a relaxation time approximation in kinetic theory that conserves spin. In an unpolarized gas, the helicity-zero spin densities diffuse with diffusion coefficient $D_s = \tau_R/5$, where $\tau_R$ is the microscopic relaxation time. The helicity-one channel supports damped spin waves that propagate at half the speed of light, while the helicity-two channel has a logarithmic branch cut and no hydrodynamic pole. A non-zero background spin potential couples the spin current to the energy-momentum tensor and the number current. At linear order in the spin potential, its orientation relative to the wave vector determines which hydrodynamic poles appear in each mixed correlator. The resulting longitudinal \textit{thermospin} and \textit{electrospin} conductivities each contain a finite contribution governed by $\tau_R$ and a zero-frequency pole whose residue is fixed by equilibrium quantities through momentum conservation.

\end{abstract}
%************************
%************************
\date{\today}
\maketitle

\vspace{-10mm}
\tableofcontents
%************************
%************************
\section{Introduction}
\label{sec:intro}
%************************
%************************
The global spin polarization of $\Lambda$ and $\Bar{\Lambda}$ hyperons measured in non-central heavy-ion collisions shows that the spin of the emitted particles retains information about the angular momentum of the collision~\cite{STAR:2017ckg}. How a local spin perturbation evolves before freeze-out is a separate \textit{dynamical question}, which has been investigated extensively~\cite{Montenegro:2017rbu,Becattini:2018duy,Hattori:2019lfp,Li:2020eon,Montenegro:2020paq,Hongo:2021ona,Hu:2021lnx,Ambrus:2022yzz,Singh:2024uld,Daher:2024bah,Wagner:2024fhf,Buzzegoli:2025zud,Buzzegoli:2026oxc,Patnaik:2026djf}. The answer depends, in particular, on whether spin can be exchanged with orbital angular momentum. In a fluid with a separately conserved spin current, a spatially uniform spin density persists~\cite{Florkowski:2017ruc,Florkowski:2019qdp,Bhadury:2020puc,Shi:2020htn,Weickgenannt:2020aaf,Florkowski:2021wvk,Weickgenannt:2022zxs}, and a disturbance of finite wavelength can propagate as a transverse spin wave~\cite{Ambrus:2022yzz,Singh:2024uld}. When spin can relax into orbital motion, even a homogeneous perturbation can decay~\cite{Hongo:2021ona}. This distinction matters when identifying the poles of a spin density correlator. 

Kinetic theory gives access to both the poles and the response at wavelengths where a hydrodynamic expansion no longer suffices~\cite{Kurkela:2017xis,Ochsenfeld:2023wxz,Hu:2024tnn,Brants:2024wrx,Zhao:2026mhx,Gavassino:2026ebx}. Previous kinetic calculations have determined dissipative corrections to the spin current and the dispersion of spin modes~\cite{Bhadury:2020cop,Hu:2022xjn,Wagner:2024fhf}. For charge and energy-momentum, the relaxation time approximation (RTA) also admits explicit results for the retarded correlators at finite frequency and wave number~\cite{Romatschke:2015gic,Bajec:2024jez}. In three spatial dimensions, the angular integral over particle velocities produces a logarithmic branch cut. The same correlator can, therefore, contain both a hydrodynamic pole and a contribution from particles streaming in different directions. We use this variational approach~\cite{Hong:2010at,Romatschke:2015gic} to ask which singularities appear in the spin response and which of them can also be excited by perturbing the energy or charge sector. Recently, these techniques have been extended to compute all retarded correlators at finite temperature and chemical potential for both massless and massive gases~\cite{Bajec:2024jez,Bajec:2025dqm}.

The mixed response is of particular interest in a polarized medium. In the rest frame, a weak flow can carry an equilibrium spin density, so a perturbation that sets the fluid in motion can also produce a spin current. A temperature or chemical potential gradient can induce spin transport through other mechanisms as well. This has been previously considered in Ref.~\cite{Liu:2020dxg}, which studied the transverse spin response to such gradients in hot nuclear matter, and in Ref.~\cite{Dey:2024cwo}, which identified cross diffusion between spin and charge in first-order spin hydrodynamics. Here, we analytically calculate the frequency and wave number dependence of the mixed correlators. In the spatially uniform limit, this allows us to distinguish the part of the conductivity carried by conserved momentum from the part that remains finite at vanishing frequency.

We consider a massless Boltzmann gas in (3+1)D, with a classical spin variable and a constant microscopic relaxation time. We use a symmetric energy-momentum tensor and impose matching conditions that conserve particle number, energy-momentum, and spin in collisions. We obtain the retarded response by perturbing the gauge field, the metric, and the spin connection about homogeneous equilibrium. At zero background spin potential, the mixed spin correlators vanish. The spin-spin correlator, nevertheless, has distinct long-wavelength behavior in each helicity channel. Namely, we find that the scalar spin density perturbation diffuses.  The vector channel meanwhile supports damped spin waves traveling at half the speed of light, while the tensor channel has a branch cut without a hydrodynamic pole. The wave speed agrees with the ultra-relativistic limit found in Refs.~\cite{Ambrus:2022yzz,Singh:2024uld}.

A non-vanishing background spin potential makes the mixed correlators non-zero already at first-order in that potential. Its orientation relative to the wave vector determines which components couple. A helicity-zero background couples operators of equal helicity, while a helicity-one background connects channels whose helicities differ by one. We collect the resulting poles and cuts in \Cref{tab:periodic}. We then use the mixed correlators to extract the thermospin and electrospin conductivities. For the longitudinal response considered explicitly below, the residue of the zero-frequency pole is fixed by equilibrium quantities, while the regular part depends on the microscopic relaxation time $\tau_R$.

The thermospin and electrospin coefficients concern gradient-driven polarization. At lower collision energies in heavy-ion collisions, a gradient of the baryon chemical potential is expected to induce a spin Hall current~\cite{Liu:2020dxg,Fu:2022myl}. This effect (and the analogous response to a temperature gradient) arise at first-order in gradients already in an unpolarized fluid~\cite{Liu:2020dxg}. They are absent in the present model, in which all mixed correlators vanish at zero spin potential. What we compute is the additional response of a fluid that is already polarized at linear order in the spin potential.

For a global polarization along the total angular momentum, a gradient within the reaction plane corresponds to the helicity-one backgrounds of \Cref{tab:periodic}, while a gradient along the angular momentum corresponds to the helicity-zero ones. Because the global polarization is largest at the lowest collision energies~\cite{STAR:2021beb,HADES:2022enx}, this polarization dependent contribution is expected to matter most there. Finally, the transport coefficients obtained here, such as $D_s$, $\sigma_s$, and $\tau_s$,  provide kinetic theory values for transport coefficients that enter dissipative spin hydrodynamics through Kubo formulas~\cite{Hu:2021lnx,Buzzegoli:2025zud}, and thereby, for spin hydrodynamic modeling of the measured polarization such as that of Ref.~\cite{Buzzegoli:2026oxc}.

The main result is summarized in the `periodic table' in \Cref{tab:periodic}, following the same convention as in the thermoelectric case in~\cite{Bajec:2024jez}. This table sketches the analytic structure of the retarded correlator in the complex frequency plane. Points denote poles of the correlators, while the squiggly line denotes the logarithmic branch cut. 

The paper is organized as follows. In \Cref{sec:RTA} we set up the RTA kinetic theory with spin and the variational approach to the retarded correlators, and in \Cref{sec:coupled} we construct the thermoelectric-spin transport matrix. The results are presented in \Cref{sec:results}. First, we consider the spin correlators for vanishing background spin potential. Next, we turn on the background spin potential and compute the thermospin correlators at finite temperature in \cref{sec:thermospin}, before turning to the electrospin correlators in \cref{sec:electrospin}. Section~\ref{sec:concl} gives the summary and outlook. Appendix~\ref{app:boltz-action} relates the force terms in the Boltzmann equation to a particle action. For the thermospin and electrospin correlators, the explicit expressions can be found in Appendix~\ref{app:correlators}.

\textbf{Conventions}. We use the mostly-plus metric $\eta_\mn={\rm diag}(-1,1,1,1)$ with $\epsilon^{0123}=+1$, so that $p^\mu u_\mu=-p^0$ in the rest frame. We adopt the Fourier convention with $e^{-i\omega t+i\textbf{k}\cdot\textbf{x}}$.

\input{periodic-table}

%************************
%************************
\section{Kinetic theory and linear response}
\label{sec:RTA}
%************************
%************************
\subsection{RTA kinetic theory with spin}
%************************
%************************

The single-particle distribution function $f=f(t,\textbf{x},\textbf{p},\textbf{s})$ evolves according to the RTA Boltzmann equation which reads
\begin{align}\label{eq:boltzmann}
    \left[p^\mu\partial_\mu -F^\mu \partial_{p^\mu}%+S^{\mu} \partial_{s^\mu}
    \right]f=\frac{p^\mu u_\mu}{\tau_R}\left(f-f_{\rm eq}\right),
\end{align}
where $\tau_R$ is the constant relaxation time. Three force terms enter the response calculation, according to which external source is applied: 
\begin{align}
    F^\mu &= \begin{cases}
        -q F^\mn p_\nu,\\
        \Gamma^\mu_\ab p^\alpha p^\beta,\\
        -\frac{1}{2}R^\mu{}_{\nu \ab}\, p^\nu s^\ab, \label{eq:f}
    \end{cases}\\
    R_{\mu\nu \ab}&=( \partial_\mu \omega_{\nu, \ab}- \partial_\nu \omega_{\mu, \ab})\label{eq:r}
\end{align}
The first term in \eqref{eq:f} gives the electromagnetic force, the second corresponds to the geodesic response to a metric perturbation, and the third term couples spin to curvature which is called Mathisson--Papapetrou force \cite{Mathisson:1937zz,Papapetrou:1951pa,Liu:2020flb}.
Eq.~\ref{eq:r} retains the part of the curvature linear in the applied spin connection $\omega_{\nu, \ab}$. Appendix~\ref{app:boltz-action} gives the world-line origin of this last force.
 % can be generated via EM fields or curvature

% The last force is the relevant one in the case of spin, the so-called Mathisson--Papapetrou force. 

%while the spin force term is $S^\mu=-\omega^\mu_\ab p^\alpha s^\beta$. However, this does not transport momentum in the linearized equation. Instead, we need an additional force term, a.k.a. the Mathisson-Papapetrou term,
% \begin{align}
%     F^\mu_{\rm spin} &= R_{\mu\nu \ab}[\omega_{\mu\ab}] p^\nu s^\ab,\\
%     R_{\mu\nu \ab}&=( \partial_\mu \omega_{\nu \ab}- \partial_\nu \omega_{\mu \ab})
% \end{align}
% See App.~\cref{app:boltz-action} for a microscopic justification. 
% We will work with a massless gas of fermions, so that~\cite{Hattori:2019ahi}
For the massless gas we use the following spin tensor definition~\cite{Hattori:2019ahi}
\begin{align}\label{eq:sab}
    s^\ab&= \frac{\epsilon^{\ab\mn}p_\mu s_\nu}{p\cdot u}.
\end{align}
where $s^\mu$ is the spin four-vector, obeying $p_\mu s^\mu=0$ and $s_\mu s^\mu=\s^2$. Only the part of $s^\mu$ transverse to both $p^\mu$ and $u^\mu$ contributes to \eqref{eq:sab}. This differs from the massless spin tensor of \cite{Hidaka:2017auj}, $\epsilon^{\mu\nu\alpha\beta}p_\alpha n_\beta/(2 p\cdot n)$, which contains a frame vector $n^\mu$ in place of a spin vector.

In the Boltzmann statistics, the equilibrium distribution function is
\begin{align}
    f_{\rm eq}=\exp\left[\frac{1}{T}\left(p^\mu u_\mu + \mu + \frac{1}{2}s^\mn \mu_\mn \right)\right],
\end{align}
where $T$ is the temperature, $u_\mu$ is the four-velocity, $\mu$ is the chemical potential and $\mu_\mn$ is the spin potential. Note that this is related to the \textit{reduced spin potential} $\Omega_\mn=\mu_\mn/T$~\cite{Becattini:2025oyi}. 
% The hydrodynamical variables are the temperature, the chemical potential, the four velocity and the spin potential, i.e., ($T$, $\mu$, $u^\mu$ and $\mu^\mn$), respectively.

% \rs{Let's call $\mu_{\mu\nu}$ as the spin potential which is related to the reduced spin potential $\Omega_\mn=\mu_\mn/T$~\cite{Becattini:2025oyi}?}

The relevant conserved moments of the distribution function are the number current, energy-momentum tensor and the spin current~\cite{Florkowski:2018fap,Weickgenannt:2021cuo,Singh:2022uyy}
\begin{align}
    J^\mu &= \intp \ints p^\mu f,\\
    T^{\mn}&= \intp \ints p^\mu p^\nu f,\\
    S^{\lambda,\mn}&= \intp \ints p^\lambda s^\mn f,
\end{align}
where the momentum measure is defined as $\intp=\int \frac{d^3 p}{(2\pi)^3p^0}$ and the spin measure is defined as $\ints=
  \frac{2\,p^0}{\pi}\int d^4s\;\delta\!\left(s^\mu s_\mu-\s^2\right)\delta\!\left(p_\mu s^\mu\right)\delta\!\left(u_\mu s^\mu\right)$, which is the average over the direction of the transverse part of $s^\mu$, normalized such that $\ints 1=2$. 
  
The number current and the energy-momentum tensor are conserved while the spin tensor is conserved due to the symmetricity of the energy-momentum tensor
\begin{align}
    \partial_\mu J^\mu &= 0,\\
    \partial_\mu T^\mn &= 0,\\
    \partial_\lambda S^{\lambda,\mn} &= 0.
\end{align}
Enforcing this in the RTA at the level of the collision kernel leads to the matching conditions~\cite{Bhadury:2020cop}
\begin{align}
    u_\alpha \, \delta J^\alpha &= \intp \ints p^\alpha u_\alpha (\delta f- \delta f_{\rm eq}) = 0,
    \label{eq:N_matching}\\
    u_\alpha \, \delta T^{\alpha\mu}&= \intp \ints p^\mu p^\alpha u_\alpha \left( \delta f- \delta f_{\rm eq}\right) = 0,
    \label{eq:T_matching}\\
    u_\rho \, \delta S^{\rho,\alpha\beta} &= \intp \ints s^\ab p^\rho u_\rho \left( \delta f- \delta f_{\rm eq}\right) = 0.
    \label{eq:S_matching}
\end{align}
These matching conditions are used to determine the local equilibrium values of the chemical potential, temperature, the three independent components of the four-velocity and six components of spin potential.

The standard variational approach to compute correlators is to turn on the sources
\begin{align}
    S\rightarrow S_{\rm new}=S+ \int d^4x\left(\delta A_\mu J^\mu+\frac{1}{2}\delta g_\mn T^\mn + \frac{1}{2}\delta\omega_{\rho,\mn} S^{\rho,\mn}\right),
    \label{eq:sources}
\end{align}
where the conserved operators are sourced by their corresponding sources, namely the gauge field $\delta A_\mu$, the metric $\delta g_\mn$ and the spin connection $\delta \omega_{\rho,\mn}$. This enables one to compute the variations from the partition function $Z= \int e^{iS_{\rm new}}$ to determine the one-point functions
\begin{align}
    \langle J^\mu\rangle = \frac{\delta \ln Z}{\delta A_\mu}:= J_0^\mu, 
\end{align}
and the two-point functions 
\begin{align}
    \langle J^\mu J^\nu\rangle = \frac{\delta^2 \ln Z}{\delta A_\mu \delta A_\nu}, 
\end{align}
and analogously for the other correlators. 
The retarded Green's functions are the two point function of the conserved operators
\begin{align}
    G_{JJ}^{\mu,\nu}(t-t^\prime,\textbf{x}-\textbf{x}^\prime) &= -i\theta(t-t^\prime) \langle \left[J^\mu(t,\textbf{x}), J^\nu(t^\prime,\textbf{x}^\prime)\right] \rangle,\\
    G_{TT}^{\mn,\ab}(t-t^\prime,\textbf{x}-\textbf{x}^\prime) &= -i\theta(t-t^\prime)  \langle \left[T^\mn(t,\textbf{x}), T^\ab(t^\prime,\textbf{x}^\prime)\right] \rangle,\\
    G_{SS}^{\lambda,\mn,\rho,\ab}(t-t^\prime,\textbf{x}-\textbf{x}^\prime) &= -i\theta(t-t^\prime) \langle \left[S^{\lambda,\mn}(t,\textbf{x}), S^{\rho,\ab}(t^\prime,\textbf{x}^\prime)\right] \rangle,
\end{align}
and the same ordering applies to mixed correlators. 

By turning on external sources, we can write the conserved currents as an expansion in the perturbations.
This amounts to studying the linear response using the variational approach, from which we can define the retarded correlators, namely
\begin{align}
    J^\mu &= J^\mu_0 - \textcolor{cyan}{G_{JJ}^{\mu,\nu}\delta A_\nu}
    -\frac{1}{2}\textcolor{orange}{G_{JT}^{\mu,\ab}\delta g_{\ab}}
    -\frac{1}{2}\textcolor{magenta}{G_{JS}^{\mu,\rho,\ab} \delta \omega_{\rho, \ab}}
    %-\textcolor{cyan}{G_{JS}^{\mu,\ab}\delta X_{\ab}}
    +\ldots,\label{eq:current-expanded}\\
    T^\mn &= T^\mn_0 - \frac{1}{2}\textcolor{cyan}{G_{TT}^{\mn,\ab}\delta g_\ab}
     -\textcolor{orange}{G_{TJ}^{\mn,\alpha}\delta A_{\alpha}}
    -\frac{1}{2}\textcolor{magenta}{G_{TS}^{\mn,\rho,\ab}\delta \omega _{\rho, \ab}}+\ldots,\label{eq:emt-expanded}\\
    S^{\lambda,\mn} &= S^{\lambda,\mn}_0 
    %-G_{SJ}^{\lambda,\mn,\alpha}\delta A_\alpha 
    -\frac{1}{2}\textcolor{magenta}{G_{SS}^{\lambda,\mn,\rho,\ab}\delta \omega _{\rho, \ab}} -\textcolor{magenta}{G_{SJ}^{\lambda,\mn,\alpha}\delta A_{\alpha}}
    -\frac{1}{2}\textcolor{magenta}{G_{ST}^{\lambda,\mn,\ab}\delta g_{\ab}}+\ldots\label{eq:spin-expanded}
\end{align}
In cyan are the correlators computed by Romatschke in the massless case \cite{Romatschke:2015gic}, while the orange correlators have been computed before for the massless gas in \cite{Bajec:2024jez}, as well as for the massive gas in \cite{Bajec:2025dqm}. In magenta are the correlators that have not been computed to the best of our knowledge in RTA, which we will presently compute. Using the variational principle, we can extract the relevant correlators
\begin{align}\label{eq:gss}
    G_{SS}^{\lambda,\mn,\rho,\ab}(\omega,k)&= -2\frac{\partial S^{\lambda,\mn}}{\partial \omega_{\rho,\ab}}, \qquad
    G_{ST}^{\lambda,\mn,\ab}=-2\frac{\partial S^{\lambda,\mn}}{\partial g_{\ab}}, \\
    G_{TS}^{\mn,\rho,\ab}(\omega,k)&= -2\frac{\partial T^{\mn}}{\partial \omega_{\rho,\ab}},\qquad
    G_{TT}^{\mn,\ab}(\omega,k)= -2\frac{\partial T^{\mn}}{\partial g_{\ab}},\label{eq:gtt}\\
    G_{JS}^{\mu,\rho,\ab}(\omega,k)& = -2\frac{\partial J^{\mu}}{\partial \omega_{\rho,\ab}},\qquad
     G_{JT}^{\mu,\ab}(\omega,k)= -2\frac{\partial J^{\mu}}{\partial g_{\ab}},\\
     G_{SJ}^{\lambda,\mn,\alpha}(\omega,k)& = -\frac{\partial S^{\lambda,\mn}}{\partial A_{\alpha}},\qquad
     G_{TJ}^{\mn,\alpha}(\omega,k)= -\frac{\partial T^{\mn}}{\partial A_{\alpha}}.\label{eq:gtj}
\end{align}
The factors of 2 follow from the metric and spin connection couplings in Eq.~\eqref{eq:sources}.
Here, all components of $\delta A_\mu$, $\delta g_\ab$, and $\delta\omega_{\rho,\ab}$ are varied independently. 

To linearly perturb the system, an external gauge, metric and spin potential perturbation will be turned on. This, in turn, will induce a change in the macroscopic variables
\begin{align}
    T(x^\mu)&=T_0 +\delta T(x^\mu),\\
    \mu(x^\mu) &=\mu_0 +\delta \mu(x^\mu),\\
    u^\mu(x^\mu) &= (1,0,0,0)+(0,\delta u^i(x^\mu)),\\
    \mu^\mn(x^\mu) &= \mu^\mn_0+\delta \mu^\mn(x^\mu),\label{eq:omega-pert}
\end{align}
as well as the change in the distribution functions about its equilibrium value ($f_0=f_{0,\rm eq}$)
\begin{align}
    f&= f_0 + \delta f,\\
    f_{\rm eq} &= f_0+ \delta f_{\rm eq}.
\end{align}
We can immediately compute the change in the equilibrium distribution function as
\begin{align}
    \delta f_{\rm eq}=\frac{f_0}{T_0}\left[\delta \mu+\left(p^0-\mu_0-\frac{1}{2}s_\mn \mu_0^\mn\right)\frac{\delta T}{T_0}+p^0 v_i \delta u^i+\frac{1}{2}s^\mn\delta \mu_\mn
    \right],
\end{align}
where $v^i = p^i/p^0$.

The subsequent Fourier transform leads to the following solution of the Boltzmann equation Eq.~\ref{eq:boltzmann}
\begin{align}
    \delta f = \frac{F^\mu \partial_{p^\mu}f_0/p^0+\delta f_{\rm eq}/\tau_R}{-i\omega +i\textbf{v}\cdot \textbf{k}+1/\tau_R}.
    \label{eq:delta-f}
\end{align}
The numerator contains the external forces acting on $f_0$ and the shift of local equilibrium fixed by Eqs.~\eqref{eq:N_matching}-\eqref{eq:S_matching}. The denominator retains the component of the particle velocity along the wave-vector. Its angular average will give the logarithm common to the retarded correlators.

Finally, we will need the following to evaluate the integrals over spin
\begin{align}
    \int_s 1 &=2, \quad \int_s s^\mu =0=\int_s s^\mn,  \quad
    \int_s s^\mn s^\ab = \frac{A}{(p\cdot u)^2} \epsilon^{\mn\rho\sigma}\epsilon^{\ab\lambda}_{\phantom{\ab\lambda}\sigma}\,p_\rho p_\lambda \, 
\end{align}
where $A=\s^2$ keeps track of the spin factor. The reversal of the spin direction leaves the integration measure invariant. This property determines which correlators can be linear in a background spin potential.
%************************
%************************
\subsection{Thermoelectric-spin transport matrix}
\label{sec:coupled}
%************************
%************************
We now adapt the construction of the thermoelectric matrix of~\cite{Bajec:2024jez} to include the spin current. In the linearized theory we write
\begin{align}\label{eq:coupled-matrix}
    \begin{pmatrix}\delta J^i\\ \delta Q^i\\ \delta S^{i,\mn}\end{pmatrix}
    =\begin{pmatrix}\textcolor{cyan}{\sigma^{ij}} & \textcolor{orange}{T_0\,\alpha^{ij}} & \textcolor{magenta}{\frac{1}{2}\gamma^{i;j,\ab}}\\ \textcolor{orange}{T_0\,\tilde\alpha^{ij}} & \textcolor{cyan}{T_0\,\bar\kappa^{ij}} & \textcolor{magenta}{\frac{1}{2}T_0\,\tilde\beta^{i;j,\ab}}\\ \textcolor{magenta}{\tilde\gamma^{i,\mn;j}} & \textcolor{magenta}{T_0\,\beta^{i,\mn;j}} & \textcolor{magenta}{\frac{1}{2}\sigma_s^{i,\mn;j,\ab}}\end{pmatrix}
    \begin{pmatrix}E_j\\ -\frac{1}{T_0}\partial_j\delta T\\ E_{j,\ab}\end{pmatrix},
\end{align}
where $E_j$ is the electric field, $E_{j,\mn}\equiv R_{j0,\mn}$ is the spin electric field\footnote{The spin connection couples to the spin as a gauge field, $qA_\mu\to\frac{1}{2}s^\ab\omega_{\mu,\ab}$, with field strength $R_{\mn,\ab}$ in place of $F_\mn$, see App.~\ref{app:boltz-action}. The name we use is in direct analogy to the electric field $E_j=F_{j0}$. }, and the heat current is
\begin{align}
    \delta Q^i=\delta T^{ti}-\mu_0\,\delta J^i-\frac{1}{2}\mu_{0,\mn}\,\delta S^{i,\mn}.
\end{align} The heat current subtracts the chemical work carried by the number and spin currents from the energy current. Here $\mu_0$ is the background chemical potential of the number current and $\mu_{0,\mn}$ is the background spin potential. The colours match those in the definition of the correlators in \cref{eq:current-expanded,eq:emt-expanded,eq:spin-expanded}. 
The diagonal entries, $\sigma, \bar{\kappa}, \sigma_s$, are the electric, heat, and spin conductivities, respectively. The off-diagonal entries describe thermoelectric ($\alpha$, $\tilde\alpha$), thermospin ($\beta$, $\tilde\beta$), and electrospin ($\gamma$, $\tilde\gamma$) transport coefficients. For instance, $\tilde\gamma^{i,\mn;j}$ measures the flow in direction $i$ of spin component $\mu\nu$ induced by an electric field along $j$. Keeping these indices explicit distinguishes a transverse spin Hall response from a longitudinal spin current.
The factors of $\frac{1}{2}$ compensate for the double counting of antisymmetric index pairs. Since the kinetic theory is time-reversal covariant, Onsager reciprocity requires the matrix to be symmetric, which is a non-trivial check of the correlators.

We now relate the fields on the right-hand side to the sources $\delta A_\mu$, $\delta\omega_{\rho,\mn}$ and $\delta g_\mn$. For a conserved charge, this is the argument of \cite{Hartnoll:2009sz,Herzog:2009xv,Hartnoll:2016apf}, used in \cite{Bajec:2024jez}. It carries over to the spin because the spin connection enters the particle action like a gauge field, with $qA_\mu\to\frac{1}{2}s^\ab\omega_{\mu,\ab}$, and a static $\omega_{t,\mn}$ acts as a spin potential (App.~\ref{app:boltz-action}). The backgrounds are therefore
\begin{align}
    \bar A_t&=\mu_0,\\
    \bar\omega_{t,\mn}&=\mu_{0,\mn}.
\end{align}
The argument has three steps.
First, a small change in temperature is equivalent to a perturbation of the time component of the metric. The thermal state is periodic in imaginary time with period $1/T$, so changing $T$ changes the proper length of the Euclidean time circle, which is what $g_{tt}$ measures. For $T_0\to T_0+\delta T$ this gives (in our convention)
\begin{align}
    \delta g_{tt}=-\frac{2\delta T}{T_0}.
\end{align}
Second, we remove $\delta g_{tt}$ by a diffeomorphism. With time dependence $e^{-i\omega t}$ we choose
\begin{align}
    \xi_t=-\frac{1}{i\omega}\frac{\delta T}{T_0}
\end{align}
and $\xi_j=0$. The metric perturbation changes as $\delta g'_\mn=\delta g_\mn+\partial_\mu\xi_\nu+\partial_\nu\xi_\mu$, which gives
\begin{align}
    \delta g'_{tt}&=0,\\
    \delta g'_{tj}&=-\frac{1}{i\omega}\frac{\partial_j\delta T}{T_0},
\end{align}
where the temperature gradient is now carried by the off-diagonal components of the metric. In other words, $i \omega \delta g'_{tj}$ supplies the thermal driving field $-\partial_j\delta T/T_0$.

Third, the same diffeomorphism acts on the background gauge fields. Both $A_\rho$ and $\omega_{\rho,\mn}$ are one-forms in the index $\rho$, and the remaining two indices of the spin connection are not affected, so they change under the Lie derivative
\begin{align}
    \delta A'_{\rho}&=\delta A_{\rho}+\bar A_{\sigma}\,\partial_\rho\xi^\sigma+\xi^\sigma\partial_\sigma\bar A_{\rho},\\
    \delta\omega'_{\rho,\mn}&=\delta\omega_{\rho,\mn}+\bar\omega_{\sigma,\mn}\,\partial_\rho\xi^\sigma+\xi^\sigma\partial_\sigma\bar\omega_{\rho,\mn}.
\end{align}
The last terms vanish for constant backgrounds. With $\xi^t=-\xi_t$, the spatial components become
\begin{align}
    \delta A'_{j}&=\delta A_{j}+\mu_0\frac{1}{i\omega}\frac{\partial_j\delta T}{T_0},\\
    \delta\omega'_{j,\mn}&=\delta\omega_{j,\mn}+\mu_{0,\mn}\frac{1}{i\omega}\frac{\partial_j\delta T}{T_0}.
\end{align}
These shifts matter even in the homogeneous transport limit.
A temperature gradient in a charged/polarized state also acts as an electric or spin electric field in the presence of a background field. At $\textbf{k}=0$, the fields are $E_j=i\omega\,\delta A_j$ and $E_{j,\mn}=i\omega\,\delta\omega_{j,\mn}$. Expressing these fields in terms of the transformed sources \eqref{eq:coupled-matrix} reads
\begin{align}\label{eq:coupled-matrix-sources}
    \begin{pmatrix}\delta J^i\\ \delta Q^i\\ \delta S^{i,\mn}\end{pmatrix}
    =\begin{pmatrix}\textcolor{cyan}{\sigma^{ij}} & \textcolor{orange}{T_0\,\alpha^{ij}} & \textcolor{magenta}{\frac{1}{2}\gamma^{i;j,\ab}}\\ \textcolor{orange}{T_0\,\tilde\alpha^{ij}} & \textcolor{cyan}{T_0\,\bar\kappa^{ij}} & \textcolor{magenta}{\frac{1}{2}T_0\,\tilde\beta^{i;j,\ab}}\\ \textcolor{magenta}{\tilde\gamma^{i,\mn;j}} & \textcolor{magenta}{T_0\,\beta^{i,\mn;j}} & \textcolor{magenta}{\frac{1}{2}\sigma_s^{i,\mn;j,\ab}}\end{pmatrix}
    \begin{pmatrix}i\omega\,\delta A'_j+i\omega\,\mu_0\,\delta g'_{tj}\\ i\omega\,\delta g'_{tj}\\ i\omega\,\delta\omega'_{j,\ab}+i\omega\,\mu_{0,\ab}\,\delta g'_{tj}\end{pmatrix}.
\end{align}
As is expected, the temperature gradient therefore couples to the heat current $\delta Q^j$ and not to $\delta T^{tj}$ alone.

Comparing \eqref{eq:coupled-matrix-sources} with \cref{eq:current-expanded,eq:emt-expanded,eq:spin-expanded}, we can determine the transport coefficients via the limit of the appropriate correlator. To obtain the correct imaginary parts, the $\omega=0$ part of each correlator has to be subtracted \cite{Hartnoll:2009sz,Herzog:2009xv,Hartnoll:2016apf,Bajec:2024jez}. We find
\begin{align}
    \sigma^{ij}(\omega)&=-\frac{1}{i\omega}\lim_{k\to0}\left[G_{JJ}^{i,j}(\omega,k)-G_{JJ}^{i,j}(0,k)\right],\\
    \alpha^{ij}(\omega)&=-\frac{1}{i\omega T_0}\lim_{k\to0}\left[G_{JQ}^{i;j}(\omega,k)-G_{JQ}^{i;j}(0,k)\right],\\
    \tilde\alpha^{ij}(\omega)&=-\frac{1}{i\omega T_0}\lim_{k\to0}\left[G_{QJ}^{i;j}(\omega,k)-G_{QJ}^{i;j}(0,k)\right],\\
    \bar\kappa^{ij}(\omega)&=-\frac{1}{i\omega T_0}\lim_{k\to0}\left[G_{QQ}^{i;j}(\omega,k)-G_{QQ}^{i;j}(0,k)\right],\\ \label{eq:kubo-gamma}
    \gamma^{i;j,\ab}(\omega)&=-\frac{1}{i\omega}\lim_{k\to0}\left[G_{JS}^{i,j,\ab}(\omega,k)-G_{JS}^{i,j,\ab}(0,k)\right],\\ \label{eq:kubo-gammat}
    \tilde\gamma^{i,\mn;j}(\omega)&=-\frac{1}{i\omega}\lim_{k\to0}\left[G_{SJ}^{i,\mn,j}(\omega,k)-G_{SJ}^{i,\mn,j}(0,k)\right],\\
    \beta^{i,\mn;j}(\omega)&=-\frac{1}{i\omega T_0}\lim_{k\to0}\left[G_{SQ}^{i,\mn;j}(\omega,k)-G_{SQ}^{i,\mn;j}(0,k)\right],\label{eq:beta-SQ}\\
    \tilde\beta^{i;j,\ab}(\omega)&=-\frac{1}{i\omega T_0}\lim_{k\to0}\left[G_{QS}^{i;j,\ab}(\omega,k)-G_{QS}^{i;j,\ab}(0,k)\right],\label{eq:beta-QS}\\
    \sigma_s^{i,\mn;j,\ab}(\omega)&=-\frac{1}{i\omega}\lim_{k\to0}\left[G_{SS}^{i,\mn,j,\ab}(\omega,k)-G_{SS}^{i,\mn,j,\ab}(0,k)\right],\label{eq:coupled-kubo}
\end{align}
where the correlators are defined as in Eqs.~\eqref{eq:gss}-\eqref{eq:gtj}. For any measured current $X^i=J^i, Q^i, S^{i,\mn}$, insertion of the heat current on the source side amounts to the combination
\begin{align}
    \frac{\delta X^i}{\delta Q^j}=2\frac{\delta X^i}{\delta g_{tj}}-\mu_0\frac{\delta X^i}{\delta A_j}-\mu_{0,\ab}\frac{\delta X^i}{\delta \omega_{j,\ab}}.
\end{align}
Note that the static subtraction removes frequency-independent contact terms. It leaves intact any transport pole associated with conserved momentum.

%************************
%************************
\section{Results}
\label{sec:results}
%************************
%************************
\subsection{Spin correlator at vanishing background spin potential}
%************************
%************************
Focusing just on the $G_{SS}$ correlator, we can safely set the background spin potential to zero, $\mu_0^\mn=0$, for the moment. The response of the spin current follows by inserting Eq.~\eqref{eq:delta-f} into its kinetic definition
\begin{align}
  \delta S^{\lambda,\mn}&=\intp \ints p^\lambda s^\mn \delta f,
\\
&=\frac{1}{2T_0}\intp  p^\lambda f_0\frac{\tau_R v^i R_{i0\ab }+\delta \mu_\ab}{1-i\omega\tau_R +i\tau_R\textbf{v}\cdot \textbf{k}}
\int_s s^\mn s^\ab,\\
&=\frac{A}{2T_0}\intp  p^\lambda f_0\frac{\tau_R v^i R_{i0\ab }+\delta \mu_\ab}{1-i\omega\tau_R +i\tau_R\textbf{v}\cdot \textbf{k}}
\frac{1}{(p\cdot u)^2}\epsilon^{\mn\rho\sigma}\epsilon^{\ab\gamma}_{\phantom{\ab\lambda}\sigma} \, p_\rho p_\gamma,
\end{align}
where $R_{i0\ab}=i\left(k_i\,\delta\omega_{0,\ab}+\omega\,\delta\omega_{i,\ab}\right)$. The curvature supplies the external drive, while $\delta \mu_{\ab}$ accounts for the spin density induced in the gas.
We need to additionally enforce the matching condition, which requires first determining the spin susceptibility
\begin{align}
    \chi_{s}^{\mn,\ab}= \frac{\partial S^{0,\mn}_{\rm eq}}{\partial  \mu_\ab}&=\intp \int_s  p^0 s^\mn \frac{\partial f_{\rm eq}}{\partial  \mu_\ab},\\
    &=\frac{1}{2T_0} \int \frac{d^3p}{(2\pi)^3}  f_0\int_s   s^\mn s^\ab,\\
   % &= \frac{A}{2T_0} \epsilon^{\mn\rho\sigma}\epsilon^{\ab\lambda}_{\phantom{\ab\lambda} \sigma} \int \frac{d^3p}{(2\pi)^3}  f_0 \frac{p_\rho p_\lambda}{(p\cdot u)^2},\\
    &=\chi_s(\delta^{\mu\alpha}\delta^{\nu\beta}-\delta^{\mu\beta}\delta^{\nu\alpha}),
\end{align}
where $\chi_s=A T_0^2/(3\pi^2)$.
Then, the matching conditions amount to evaluating
\begin{align}
    \delta S^{0,\mn} = \chi_s^{\mn,\ab}\delta \mu_\ab.
\end{align}
Finally, the retarded correlator is given by \cref{eq:gss}. As a cross-check, we can determine the susceptibility in the static limit by taking the $\omega\rightarrow0$ and finding that, indeed, $G_{SS}^{0,\mn,0,\ab}(0,k) = -2\chi_s^{\mn,\ab}$. The factor of 2 comes from the sum over both orderings of the antisymmetric index pair in \eqref{eq:spin-expanded}. There are $(4\cdot6)^2=576$ components once antisymmetrization is taken into account. Choosing $\textbf{k}$ along $z$, 144 of them are non-zero. All of these are linear combinations of the five correlators given below up to contact terms. The relations follow from the Ward identities
\begin{align}
    \partial_\lambda G_{SS}^{\lambda,\mn,\rho,\ab}(\omega,k)=0,
\end{align}
where the equality holds up to contact terms. Additionally, $S^\mu_{~~\mu\alpha}=0$ and $S^{[\lambda,\mn]}=0.$
We will orient the momentum along the $z-$direction without loss of generality, $k^\mu=(\omega,0,0,k)$. The equilibrium state, characterized by $u^\mu=(1,0,0,0)$, and $k^\mu$ are both invariant under rotations about $x^3$. The retarded correlators are invariant under the residual $SO(2)$ symmetry associated to the perturbations, which results in the decoupled helicity 0, 1 and 2 channels\footnote{In \cite{Bajec:2024jez}, the channels were referred to as `spin'. Due to the possible confusion with this nomenclature in the case of a spin fluid, we will opt to use `helicity' instead.}. 

In discussing the analytic structure of the correlators, we note that all of the correlators contain the standard RTA logarithmic branch cut, with branch points at $\omega = \pm k -\frac{i}{\tau_R}$. For compactness, we will define
\begin{align}\label{eq:L-def}
    L\equiv \ln\frac{\omega-k+i/\tau_R}{\omega+k+i/\tau_R}.
\end{align}
We will find that the poles of the correlators are the zeros of
\begin{align}
    D_{\rm diff}&=2k\tau_R\left(3+2k^2\tau_R^2-3i\omega\tau_R\right)+3iL\left[(1-i\omega\tau_R)^2+k^2\tau_R^2\right],\label{eq:Ddiff}\\
    D_\pm&=2k\tau_R\left(4k^2\tau_R^2\pm6ik\tau_R-3+3i\omega\tau_R\right)-3iL\left(1-i\omega\tau_R\mp ik\tau_R\right)^2,\label{eq:Dpm}\\
    D_{\rm snd}&=2k\tau_R\left(k^2\tau_R^2+3i\omega\tau_R\right)+iL\left(k^2\tau_R^2+3i\omega\tau_R+3\omega^2\tau_R^2\right),\label{eq:Dsnd}
\end{align}
which correspond to diffusion, spin waves and sound, respectively. $D_{\rm snd}$ appears in the thermospin and electrospin correlators discussed in \Cref{sec:finite-spin-density}, but for completeness and future convenience we include it here.

\vspace{2mm}
\noindent \ding{104} \textbf{Helicity 0. } These correlators consist of operators which are invariant under rotations in $SO(2).$ There is only one analytic structure in this channel, namely
\begin{align}
   \frac{1}{\chi_s} G_{SS}^{t,tz,t,tz}&=\frac{1}{\chi_s} G_{SS}^{t,xy,t,xy},\nonumber\\&=-\frac{2}{D_{\rm diff}}\left[ \left(3 L (\tau_R \omega +i) \left(k^2 \tau_R^2-(\tau_R \omega +i)^2\right)+ 2 k \tau_R \left(2 k^2 \tau_R^2-3
   (\tau_R \omega +i)^2\right)\right)\right].
\end{align}
From the pole, we can determine the dispersion relation, which is diffusive, namely 
\begin{align}
    \omega(k)=-\frac{i\tau_R}{5}k^2 +\ldots
\end{align}
Thus, a modulation of either density decays at a rate proportional to the inverse square of its wavelength.
Alternatively, we can extract the spin diffusion coefficient via the Kubo formula
\begin{align}
     D_s=-\lim_{\omega\rightarrow0}\lim_{k\rightarrow 0}\frac{\omega}{2\chi_s  k^2}\text{Im}\,G_{SS}^{t,xy,t,xy}=\frac{\tau_R}{5},
\end{align}
and likewise the timescale on which it diffuses
\begin{align}
    2\chi_s D_s\tau_s=\lim_{\omega\rightarrow0}\lim_{k\rightarrow 0}\frac{1}{k^2}\text{Re}\,G_{SS}^{t,xy,t,xy}=\frac{2\chi_s\tau_R^2}{5},
\end{align}
so that $\tau_s=\tau_R$, which characterizes the frequency dependence of the response. The mixed component $G_{SS}^{t,tz,t,xy}$ vanishes. A spatially uniform spin density remains conserved.

\vspace{2mm}
\noindent \ding{104} \textbf{Helicity 1.} Correlators in this channel have operators that transform like vectors under the $SO(2)$ symmetry. There are two unique correlator structures: 
\begin{align}
    \frac{1}{\chi_s}G_{SS}^{t,ty,t,ty}&=\frac{-2}{D_+ D_-}\Big[9 i L^2 (\tau_R \omega +i) \left(-k^2 \tau_R^2+(\tau_R \omega +i)^2\right)^2\nonumber\\
    &+12 L \left(2 k^5 \tau_R^5 (\tau_R \omega
   +2 i)+k^3 \tau_R^3 (\tau_R \omega +i)^2 (2 \tau_R \omega
   -5 i)+3 i k \tau_R (\tau_R \omega +i)^4\right)\nonumber\\
   &+4 k^2 \tau_R^2 \left(16 k^4 \tau_R^4+12 k^2 \left(\tau_R^4 \omega
   ^2+\tau_R^2\right)+9 i (\tau_R \omega +i)^3\right)\Big],\nonumber\\
   \frac{1}{\chi_s}G_{SS}^{t,ty,t,yz}&=\frac{96 k^4 \tau_R^5}{D_+ D_-}\left(L \tau_R \omega^2 + 2 k \tau_R \omega + i L \omega\right),
\end{align}
The remaining components follow from $G_{SS}^{t,tx,t,tx}=G_{SS}^{t,xz,t,xz}=G_{SS}^{t,yz,t,yz}=G_{SS}^{t,ty,t,ty}$ and $G_{SS}^{t,tx,t,xz}=G_{SS}^{t,xz,t,tx}=G_{SS}^{t,yz,t,ty}=G_{SS}^{t,ty,t,yz}$. These correlators propagate like spin waves, with dispersion given by 
\begin{align}
    \omega(k)=\pm\frac{1}{2}k -\frac{3i\tau_R}{20}k^2 +\ldots
\end{align}
A perturbation in this channel can therefore propagate in either direction along $z$ with speed $1/2$ at long wavelengths.

The above result matches the analytically derived dispersion relation in Refs.~\cite{Ambrus:2022yzz,Singh:2024uld} for $\mathfrak{s} = \sqrt{3}/2$.
Note that the above spin modes behave as hydrodynamic (gapless) modes in the low-momentum limit. This behavior originates from the fact that the spin current is a conserved quantity in this work, whereas if the spin current is not conserved, then we will have non-hydrodynamic modes~\cite{Hongo:2021ona}.

\vspace{2mm}
\noindent \ding{104} \textbf{Helicity 2.} As in the $\langle TT\rangle$ correlators discussed in \cite{Bajec:2024jez}, there are no poles in the helicity 2 channel. In order to isolate the helicity 2 channel, it is necessary to consider the difference due to the antisymmetry of the indices
\begin{align}
    \frac{1}{\chi_s}(G_{SS}^{x,xz,x,xz}-G_{SS}^{y,yz,x,xz})&=\frac{\omega  \left(2 k \tau_R (\tau_R \omega +i) \left(k^2
   \tau_R^2+3 (\tau_R \omega +i)^2\right)-3 L \left(k^4 \tau_R^4-(\tau_R \omega +i)^4\right)\right)}{8 k^5 \tau_R^4},\\
   \frac{1}{\chi_s}(G_{SS}^{x,xz,x,tx}-G_{SS}^{y,yz,x,tx})&=\frac{\omega  \left(3 L (\tau_R \omega +i) \left(k^2 \tau_R^2-(\tau_R \omega +i)^2\right)+2 k \tau_R \left(2 k^2
   \tau_R^2-3 (\tau_R \omega +i)^2\right)\right)}{4 k^4 \tau_R^3},
\end{align}
In analogy to the shear viscosity in the helicity 2 channel of the $\langle TT\rangle$ correlator, we can extract the spin shear coefficient using the Kubo formula (see \cite{Dey:2024cwo} for Kubo formulae of the same type)
\begin{align}
   \eta_s= -\lim_{\omega\rightarrow0}\lim_{k\rightarrow 0}\frac{1}{\omega \chi_s}\text{Im}\left(G_{SS}^{x,xz,x,xz}-G_{SS}^{y,yz,x,xz}\right) = \frac{3\tau_R}{5}.
\end{align}
Additionally, we can extract the spin conductivity from \cref{eq:coupled-kubo} to find
\begin{align}\label{eq:coupled-sigma}
\sigma_s(\omega)\equiv\frac{2\chi_s\tau_R}{5\left(1-i\omega\tau_R\right)} \xrightarrow{\omega = 0} \frac{2}{5}\, \chi_s\tau_R.
\end{align}
In an abuse of notation, we will refer to the zero frequency limit of the above as the spin conductivity $\sigma_s $.
%************************
%************************
\subsection{Correlators for finite spin potential, \texorpdfstring{$\mu_0^\mn$}{}}\label{sec:finite-spin-density}
%************************
%************************
Here, we discuss the effect of additionally turning on a perturbation in the background metric, which will induce temperature and velocity fluctuations. To have such fluctuations couple to the spin hydro sector, it is necessary to switch on the background spin potential. This is completely analogous to the thermoelectric case, which was studied in the RTA in \cite{Bajec:2024jez,Bajec:2025dqm}, where it was necessary to have a non-zero chemical potential to induce cross coupling in the $\langle JT\rangle$ correlators. In terms of the retarded correlators, we will have additional access to the cross terms in \eqref{eq:emt-expanded} and \eqref{eq:spin-expanded}.

However, unlike in the thermoelectric case where the chemical potential is a scalar, here $\mu_0^\mn$ is a tensor quantity. This leads to a complication in integrating over the equilibrium distribution function. As such, we will work at linearized order in the spin potential
\begin{align}\label{eq:f0-spin}
    f_0=\exp\left[-\frac{p^0}{T_0}+\frac{1}{2T_0}s^\mn\mu_{0,\mn}\right]
    = e^{-p^0/T_0}\left(1+\frac{1}{2T_0}s^\mn\mu_{0,\mn}\right)+\mathcal{O}\left(\mu^2_{0,\mn}\right).
\end{align}
Note that a non-zero spin potential introduces anisotropy in the background. This linearization is similar to the expansion in $\hbar$ typically used in spin hydrodynamics \cite{Florkowski:2018fap,Weickgenannt:2020aaf,Bhadury:2022ulr,Chiarini:2024cuv,Abboud:2025shb}.

First, we note that the analytic structure of $G_{TT}$ remains the same as discussed in \cite{Romatschke:2015gic} (see also \cite{Bajec:2024jez} for a complete discussion). This is due to the fact that the integrand is odd in $s^\mn$, so all spin effects vanish at this order~\cite{Florkowski:2018fap}. 
Likewise, the $\langle SS \rangle$ correlators receive no contribution at this order, since the integrand in their computation contains three factors of $s^\mn$.

The cross correlators, corresponding to $\langle ST\rangle$ and $\langle JS\rangle$, will contribute at linear order in $\mu_0^\mn$. We note that, like in the thermoelectric discussion \cite{Bajec:2024jez}, working simultaneously at finite temperature and chemical potential means that the mixed correlators inherit the dispersion relations from the uncoupled case. 
%************************
%************************
\subsubsection{Thermospin transport}
\label{sec:thermospin}
%************************
%************************
Here, we will consider the complete set of correlators Eqs.~\eqref{eq:gss}-\eqref{eq:gtj} and discuss the classification of the correlators, as well as the transport coefficients that we can extract, saving the  explicit expressions for the thermospin correlators to Appendix~\ref{app:correlators}. In what follows, we will organize the thermospin correlators in terms of the direction of the spin potential and, within each, in terms of the helicity, as in the previous section. With the source normalization of \eqref{eq:emt-expanded}-\eqref{eq:spin-expanded}, all components and all backgrounds satisfy the Onsager relation
\begin{align}
G_{TS}^{\mn,\lambda,\ab}=G_{ST}^{\lambda,\ab,\mn}+\text{const},
\end{align}
where the constant is a contact term independent of $\omega$ and $k$ and proportional to $\chi_s\mu_0^\mn$. For example, $G_{TS}^{tt,t\,tz}=G_{ST}^{t,tz,tt}-6\chi_s\mu_0^{tz}$.

\begin{table}[htb]
\centering
\begin{tabular}{c@{\ \ \ }c@{\ \ \ }l@{\ \ \ }l}
\hline\hline
Background & Helicity & Correlator & Dispersion\\
\hline
\multirow{3}{*}{$\mu_0^{tz}$ $[\mu_0^{xy}]$} & $0$ & $G_{ST}^{t,tz,tt}$ $[G_{ST}^{t,xy,tt}]$ & sound, diffusion\\
 & $1$ & $G_{ST}^{t,tx,tx}$ $[G_{ST}^{t,tx,ty}]$ & diffusion, spin waves\\
 & $2$ & $G_{ST}^{x,xz,xx}-G_{ST}^{x,xz,yy}$, $G_{ST}^{x,tx,xx}-G_{ST}^{x,tx,yy}$ & no pole\\
\hline
\multirow{4}{*}{$\mu_0^{tx}$ $[\mu_0^{xz}]$} & $0$ & $G_{ST}^{t,tz,tx}$, $G_{ST}^{t,xy,ty}$ & diffusion\\
 & $1$ & $G_{ST}^{t,tx,tt}$, $G_{ST}^{t,xz,tt}$ & sound, spin waves\\
 & $1$ & $G_{ST}^{t,tx,xx}-G_{ST}^{t,tx,yy}$, $G_{ST}^{t,xz,xx}-G_{ST}^{t,xz,yy}$ & spin waves\\
 & $2$ & $G_{ST}^{x,xz,tx}$, $G_{ST}^{y,tx,ty}$, $G_{ST}^{y,ty,tx}$ $[G_{ST}^{x,yz,ty}]$ & diffusion\\
\hline\hline
\end{tabular}
\caption{Classification of the non-zero thermospin correlators to linear order in $\mathcal{O}(\mu_0^\mn)$ with the momentum $\textbf{k}$ along $z$. The second column gives the helicity of $S^{\lambda,\mn}$. For the backgrounds $\mu_0^{tz}$ (and $\mu_0^{xy}$ in square brackets) both operators have the same helicity. For the backgrounds $\mu_0^{tx}$ (and $\mu_0^{xz}$ in square brackets) the helicity of $T^\mn$ differs by one from that of $S^{\lambda,\mn}$.}
\label{tab:thermospin}
\end{table}

The thermospin coefficients $\beta$ and $\tilde\beta$ of the transport matrix \eqref{eq:coupled-matrix} follow from $G_{SQ}$ and $G_{QS}$ through \eqref{eq:beta-SQ}-\eqref{eq:beta-QS}. For simplicity and clarity, we consider the background $\mu_s\equiv\mu_{0,tz}$ with currents along $\textbf{k}$ and suppress the indices. As in \cite{Bajec:2024jez}, the thermospin coefficient consists of a finite part and a pole at $\omega=0$ whose weight is fixed by thermodynamics
\begin{align}
    \beta=\tilde\beta&=-\frac{\mu_s}{T_0}\,\sigma_s-\frac{\mu_0}{T_0}\,\tilde\gamma_Q-\frac{1}{i\omega}\,\frac{n_s s_0}{\varepsilon+P},\label{eq:coupled-alpha}
\end{align}
where $\sigma_s$ is the spin conductivity \eqref{eq:coupled-sigma}, $\tilde\gamma_Q$ is the finite part of the electrospin coefficient
and $s_0=(\varepsilon+P-\mu_0n_0)/T_0$ is the entropy density to linear order in the spin potential. This has the analogous form of the thermoelectric coefficient of \cite{Bajec:2024jez}, $\alpha=-\frac{\mu_0}{T_0}\sigma_Q-\frac{1}{i\omega}\frac{n_0s_0}{\varepsilon+P}$, with the number density $n_0$ replaced by the spin density
\begin{align}\label{eq:ns}
    n_s\equiv\frac{\partial S^{z,tz}_{\rm eq}}{\partial u^z}=\frac{6}{5}\chi_s\,\mu_s.
\end{align}
Thermodynamically, $n_s$ is the static susceptibility of the spin current with the momentum density, in the same way that $n_0$ and $\varepsilon+P$ are those of the number current and of the momentum density itself. Thus, $n_s$ measures how much of the selected spin current is carried by motion of the fluid.

The Ward identities imply that the conductivities satisfy
\begin{align}
    \left(\mu_0\,\tilde\gamma+\mu_s\,\sigma_s+T_0\,\beta\right)i\omega&=-n_s,\label{eq:coupled-ward-S}\\  \left(\bar\kappa+\mu_0\,\tilde\alpha+\mu_s\,\tilde\beta\right)i\omega&=-s_0.\label{eq:coupled-ward-Q}
\end{align}
At vanishing number chemical potential, $\mu_0=0$, the thermospin coefficient is explicitly written as
\begin{align}\label{eq:beta-number}
    \beta(\omega)=\frac{\chi_s\,\mu_s}{T_0}\left[-\frac{2\tau_R}{5\left(1-i\omega\tau_R\right)}+\frac{6}{5}\frac{i}{\omega}\right].
\end{align}
The two terms have different physical origins. The first term is the dissipative part, which is finite as $\omega\to0$. It inherits the microscopic relaxation time from the spin conductivity. The second term is the Drude pole at $\omega=0$, which arises because momentum is conserved, as in the thermoelectric case. 
%************************
%************************
\subsubsection{Electrospin transport}
\label{sec:electrospin}
%************************
%************************
The number current and the spin current are coupled at linear order in $\mu_0^\mn$ through the correlators $G_{JS}$ and $G_{SJ}$. The non-zero components and their poles are classified in \cref{tab:electrospin}. The corresponding entries of the transport matrix \eqref{eq:coupled-matrix} are $\gamma$ and $\tilde\gamma$, which follow from $G_{JS}$ and $G_{SJ}$ through the Kubo formula equations~\eqref{eq:kubo-gamma}-\eqref{eq:kubo-gammat}. For simplicity and clarity, we consider the background $\mu_s\equiv\mu_{0,tz}$ with currents along $\textbf{k}$ and suppress the indices. The longitudinal electrospin conductivity is
\begin{align}\label{eq:coupled-beta}
    \gamma=\tilde\gamma=\tilde\gamma_Q-\frac{1}{i\omega}\,\frac{n_0\,n_s}{\varepsilon+P},
\end{align}
with the finite part as
\begin{align}
    \tilde\gamma_Q=\frac{n_0}{\varepsilon+P}\,\mu_s\,\sigma_s.
\end{align}
The pole has the form of the term $\frac{n_0^2}{\varepsilon+P}$ in the electric conductivity of \cite{Bajec:2024jez}. 
In Eq.~\eqref{eq:coupled-beta}, the residue of the pole involves the product $n_0 n_s$: an electric field drives the momentum through its overlap with number current, and that momentum carries a spin current though the susceptibility in Eq.~\eqref{eq:ns}. The momentum susceptibility $\varepsilon+P$ converts between uniform velocity and momentum density.
The Ward identity for the number current reads as
\begin{align}
    \left(\mu_0 \sigma+\mu_s \gamma+T_0 \alpha\right)i\omega&=-n_0.\label{eq:coupled-ward-J}
\end{align}
For the massless Boltzmann gas $n_0/(\varepsilon+P)=1/(4T_0)$, resulting to
\begin{align}
    \tilde\gamma(\omega)=\frac{\chi_s \mu_s}{T_0}\left[\frac{\tau_R}{10\left(1-i\omega\tau_R\right)}+\frac{3}{10}\frac{i}{\omega}\right].
\end{align}
As for the thermospin coefficient, the first term is the dissipative part and the second is a pole at $\omega=0$. The latter has a simple interpretation: an electric field accelerates the fluid, and a polarized fluid in motion carries a spin current, which is not damped because momentum is conserved. In heavy-ion collisions the electric field is replaced by the gradient of the baryon chemical potential\footnote{See Refs.~\cite{Liu:2020dxg,Fu:2022myl,Buzzegoli:2022qrr,Buzzegoli:2026sge} for the study of spin Hall effect in the context of heavy-ion collisions.} with the gradient of the temperature giving an analogous contribution \cite{Liu:2020dxg,Fu:2022myl}, which in our notation is $\beta$.

\begin{table}[htb]
\centering
\renewcommand{\arraystretch}{1.25}
\begin{tabular}{c@{\ \ \ }c@{\ \ \ }l@{\ \ \ }l}
\hline\hline
Background & Helicity & Correlator & Dispersion\\
\hline
\multirow{2}{*}{$\mu_0^{tz}$ $[\mu_0^{xy}]$} & $0$ & $G_{JS}^{t,t,tz}$ $[G_{JS}^{t,t,xy}]$ & sound, diffusion\\
 & $1$ & $G_{JS}^{x,t,tx}$ $[G_{JS}^{x,t,yz}]$, $G_{JS}^{x,t,xz}$ $[G_{JS}^{x,t,ty}]$ & diffusion, spin waves\\
\hline
\multirow{3}{*}{$\mu_0^{tx}$, $\mu_0^{xz}$} & $0$ & $G_{JS}^{x,t,tz}$, $G_{JS}^{y,t,xy}$ & diffusion\\
 & $1$ & $G_{JS}^{t,t,tx}$, $G_{JS}^{t,t,xz}$ & sound, spin waves\\
 & $2$ & $G_{JS}^{x,x,tx}$, $G_{JS}^{x,x,xz}$ & diffusion\\
\hline\hline
\end{tabular}
\caption{Dispersion relations of the poles of the non-zero electrospin correlators to linear order in $\mu_0^\mn$, for the momentum of the perturbation along the $z$-direction. The second column refers to the helicity of $S^{\lambda,\mn}$. For the backgrounds $\mu_0^{tz}$ (and $\mu_0^{xy}$ in square brackets) the number current has the same helicity. Note that there are no helicity-$2$ entries, since $J^\mu$ has no helicity-$2$ component. For the backgrounds $\mu_0^{tx}$ and $\mu_0^{xz}$ the helicity of the number current differs by one.}
\label{tab:electrospin}
\end{table}
%************************
%************************
\section{Conclusion and outlook}
\label{sec:concl}
%************************
%************************
We calculated the retarded two-point functions of the spin current in a massless Boltzmann gas, including its response to perturbations of the metric and the gauge field. The relaxation time approximation allowed us to retain the frequency and wave number dependence of the correlators and then take their hydrodynamic limits. An important assumption throughout is that collisions conserve spin separately. The relaxation time $\tau_R$ thus sets the rate at which the distribution approaches local equilibrium, while a spatially uniform spin density persists.

In an unpolarized gas, the fate of a spin density perturbation depends on its helicity with respect to the wave vector. The helicity-zero components diffuse. The diffusion pole and the Kubo limit of the density correlator give the same spin diffusion coefficient, $D_s = \tau_R/5$ in natural units. The helicity-one components support two spin waves that travel in opposite directions at half the speed of light, with an attenuation rate quadratic in the wave number. The helicity-two spin current correlator has a logarithmic branch cut but no hydrodynamic pole. Its low-frequency limit nevertheless gives a finite spin shear coefficient.

A weak equilibrium spin potential changes which probes can excite these modes. The spin-spin correlator receives no correction linear in the potential since the corresponding integrand is odd in the spin four-vector. The mixed correlators with the energy-momentum tensor and the number current, on the other hand, are already non-zero at this order. A background component of helicity zero couples operators of equal helicity, while a component of helicity one couples operators whose helicities differ by one. The poles in these mixed correlators can all be traced to the unpolarized problem. What the background changes at this order is the response to a given source. Depending on the orientation of the background, the same mixed correlator can contain both a spin wave pole and a sound or diffusion pole.

The homogeneous longitudinal response illustrates the role of momentum conservation directly. An electric field accelerates the gas, and fluid motion carries spin when the equilibrium spin density is non-vanishing. This gives a zero-frequency pole in the electrospin conductivity, with a residue fixed by the number density, the spin density, and the enthalpy density. The thermospin conductivity has the corresponding pole with the entropy density in place of the number density. Both conductivities also contain a regular contribution whose frequency dependence is fixed by $\tau_R$.

A natural extension would be to repeat the calculation for a gas of massive particles~\cite{Ambrus:2022yzz}. The transverse spin waves found here travel at half the speed of light in the long-wavelength limit. Following their poles as a function of $m/T$ would give both the change in propagation speed and the attenuation of the waves.

A separate question concerns the assumption used in our work that spin is conserved in collisions. Allowing collisions to exchange angular momentum between spin and orbital motion would give a spatially uniform spin perturbation a channel through which to relax. The retarded correlators would then allow us to see over what range of wavelengths a transverse spin disturbance can propagate before this relaxation dampens it. It would also be useful to include spin precession explicitly in the kinetic equation and to formulate the response in a background with torsion~\cite{Gallegos:2021bzp,Gallegos:2022jow,Shukla:2026xig}. 

Finally, a comparison with a strongly coupled calculation (see \cite{Armas:2025fvo}) with the same conservation laws could establish which features of the mixed response persist beyond the RTA. The zero-frequency pole due to conserved momentum provides a reference point for such a comparison, while the regular parts of the conductivities probe the microscopic dynamics.

%************************
%************************
\begingroup\renewcommand{\addcontentsline}[3]{}\acknowledgments\endgroup%\acknowledgments
%************************
%************************
We acknowledge the Galileo Galilei Institute for Theoretical Physics, Florence, for its hospitality during the workshop ``Foundations and Applications of Relativistic Hydrodynamics (14 Apr -- 16 May 2025)'' where the idea of this project was initiated. R.S. acknowledges the support of the Humboldt research fellowship for postdocs from the Alexander von Humboldt Foundation. A.S. is supported by funding through the UL Startup project (UNLOCK) of the Slovenian Research Agency under contract no. SN-ZRD/22-27/510 and ARIS project N1-0465. We acknowledge the use of AI tools (Claude \& OpenAI) for cross-checking the calculations and for proof-reading the manuscript. The authors take full responsibility for the content of the manuscript.
%************************
%************************
\appendix
%************************
%************************
\section{From action to Boltzmann}
\label{app:boltz-action}
%************************
%************************
The action of a particle charged by a 1-form gauge field is
\begin{align}
    S=-\int d\tau \left( m\sqrt{-\dot{x}^\mu\dot{x}_\mu} -q  A_\mu \dot{x}^\mu\right).
\end{align}
where $\dot{x}=\frac{dx}{d\tau}.$ Following the variational principle, the Lorentz-force equation reads
\begin{align}\label{geodesic}
    m\ddot{x}^\mu = q F^\mn \dot{x}_\nu.
\end{align}
Since the collisionless part of the Boltzmann equation is just a collection of $N$ such particles, one follows standard techniques (see e.g.~Chapter 8 of \cite{Gorbunov:2011zzc}) to find the Lorentz force enters the Boltzmann equation. 

Next, consider the action of a particle in the presence of the spin potential
\begin{align}
    S=-\int d\tau \left( m\sqrt{-\dot{x}^\mu\dot{x}_\mu} -\frac{1}{2}s^\ab\omega_{\mu\ab} \dot{x}^\mu\right).
\end{align}
Going through the algebra, one finds
\begin{align}\label{spin-geodesic}
    m\ddot{x}_\mu = \frac{1}{2}R_{\mn\ab} \dot{x}^\nu s^\ab,
\end{align}
with $R_{\mn\ab}$ defined in \cref{eq:r}. For massless particles, one uses an affine parameter $\lambda$ with $p^\mu=dx^\mu/d\lambda$ and \cref{eq:sab}, to find the analogous expression 
\begin{align}\label{spin-geodesic-massless}
   \frac{dp_\mu}{d\lambda} = \frac{1}{2}R_{\mn\ab} p^\nu s^\ab.
\end{align}
%************************
%************************
\section{Explicit expressions for the correlators}
\label{app:correlators}
%************************
%************************
Here we list the $\mathcal{O}(\mu_{0,\mn})$ correlators of \cref{sec:thermospin}. In this appendix all correlators should be thought of as the corrections linear in $\mu_0^\mn$. We set $\tau_R=1$, which is restored by $\omega\to\omega\tau_R$, $k\to k\tau_R$ and an overall factor $\tau_R$ of the correlators. 
 The backgrounds are grouped by their helicity. Within each group, the components are ordered by the helicity of the first operator, $S^{\lambda,\mn}$. Only independent components are listed with the others following from the conservation of the spin current, the vanishing of the trace and of the totally antisymmetric part of the spin current, $S^{\lambda,}{}_{\lambda}{}^{\nu}=0$ and $S^{[\lambda,\mn]}=0$.
\allowdisplaybreaks
%************************
%************************
\subsection{Helicity-\texorpdfstring{$0$}{} backgrounds \texorpdfstring{$\mu_{0,tz}$}{} and \texorpdfstring{$\mu_{0,xy}$}{}}
%************************
%************************
These are the two backgrounds of helicity $0$, namely those aligned with $k^\mu$. We give the correlators for $\mu_{0,tz}$ explicitly and then relate those for $\mu_{0,xy}$ to them.

\medskip\noindent\textbf{Background $\mu_{0,tz}$.}

\begin{itemize}
\item \textit{Helicity $0$.}
\begin{align}
    G_{ST}^{t,tz,tt}&=\frac{-6}{D_{\rm diff} D_{\rm snd}}\Big[4 k^2 (4 k^4-3 k^2 \omega^2-3 i k^2 \omega+6 k^2+9 \omega^2+9 i \omega)\nonumber\\
    &+2 k\big(3 k^4 \omega+10 i k^4+9 k^2 \omega+12 i k^2+36 i \omega^2-18 \omega\nonumber\\
    &-3 k^2 \omega^3-9 i k^2 \omega^2+18 \omega^3\big)L\nonumber\\
    &+3 (i k-i \omega+1) (k+\omega+i) (k^2 \omega+2 i k^2+3 i \omega^2-3 \omega)L^2\Big],\\
    G_{JS}^{t,t,tz}&=\frac{1}{2 D_{\rm diff} D_{\rm snd}}\Big[-4 k^2 (4 k^2+3 i \omega) (2 k^2-3 \omega^2-6 i \omega+3)\nonumber\\
    &-2 k\big(12 k^4 \omega-12 k^2 \omega^3+20 i k^4-33 i k^2 \omega^2-18 i \omega^4+45 k^2 \omega+54 \omega^3\nonumber\\
    &+24 i k^2+54 i \omega^2-18 \omega\big)L\nonumber\\
    &+3 (k-\omega-i) (\omega+i) (k+\omega+i) (-4 i k^2-3 i \omega^2+3 \omega)L^2\Big].
\end{align}
\item \textit{Helicity $1$.}
\begin{align}
    G_{ST}^{t,tx,tx}&=\frac{24}{D_{\rm diff} D_+D_-}\Big[4 k^4 \omega (4 k^2+3 i \omega-3) (2 k^2-3 \omega^2-6 i \omega+3)\nonumber\\
    &+12 k^3 \omega\big(2 k^4 \omega+3 i k^4+4 k^2 \omega+i k^2-12 \omega-3 i\nonumber\\
    &-2 k^2 \omega^3-5 i k^2 \omega^2-3 i \omega^4+12 \omega^3+18 i \omega^2\big)L\nonumber\\
    &+9 k^2 \omega (\omega+i) (i k-i \omega+1) (k-i \omega+1) (k+i \omega-1) (k+\omega+i)L^2\Big],\\
    G_{ST}^{t,xz,tx}&=\frac{-3}{D_{\rm diff} D_+D_-}\Big[8 k^3 (16 k^4+12 k^2-9 \omega^2-18 i \omega+9) (2 k^2-3 \omega^2-6 i \omega+3)\nonumber\\
    &+12 k^2\big(32 i k^6+72 i k^4+189 k^2 \omega+63 i k^2+135 \omega+27 i\nonumber\\
    &+16 k^6 \omega-72 i k^4 \omega^2+128 k^4 \omega-189 i k^2 \omega^2-270 \omega^3-270 i \omega^2\nonumber\\
    &-16 k^4 \omega^3-63 k^2 \omega^3+27 \omega^5+135 i \omega^4\big)L\nonumber\\
    &+18 k (k-\omega-i) (k+\omega+i)\big(8 i k^4 \omega-10 k^4+30 i k^2 \omega-15 k^2+36 i \omega-9\nonumber\\
    &+15 k^2 \omega^2-9 \omega^4-36 i \omega^3+54 \omega^2\big)L^2 -27 (\omega+i) (k-\omega-i)^3 (k+\omega+i)^3 L^3\Big],\\
    G_{JS}^{x,t,tx}&=\frac{1}{2 k D_{\rm diff} D_+D_-}\Big[8 k^3 \omega\big(64 k^6-96 k^4 \omega^2-132 i k^4 \omega-36 i k^2 \omega^3\nonumber\\
    &+36 k^4+180 k^2 \omega^2-27 \omega^4+252 i k^2 \omega-108 i \omega^3-108 k^2+162 \omega^2+108 i \omega-27\big)\nonumber\\
    &+12 k^2 \omega\big(32 k^6 \omega-32 k^4 \omega^3+44 i k^6-88 i k^4 \omega^2-24 i k^2 \omega^4\nonumber\\
    &+44 k^4 \omega+171 k^2 \omega^3-27 \omega^5-12 i k^4+369 i k^2 \omega^2-135 i \omega^4\nonumber\\
    &-321 k^2 \omega+270 \omega^3-99 i k^2+270 i \omega^2-135 \omega-27 i\big)L\nonumber\\
    &+18 k \omega (k-\omega-i) (k+\omega+i)\big(8 i k^4 \omega+4 i k^2 \omega^3-4 k^4-29 k^2 \omega^2+9 \omega^4\nonumber\\
    &-46 i k^2 \omega+36 i \omega^3+21 k^2-54 \omega^2-36 i \omega+9\big)L^2\nonumber\\
    &-27 \omega (\omega+i) (-k+\omega+i)^3 (k+\omega+i)^3L^3\Big],\\
    G_{JS}^{x,t,xz}&=\frac{1}{4 D_{\rm diff} D_+D_-}\Big[-8 k^3\big(128 k^6-192 k^4 \omega^2-384 i k^4 \omega\nonumber\\
    &+108 i k^2 \omega^3+288 k^4-396 k^2 \omega^2+135 \omega^4-504 i k^2 \omega+513 i \omega^3\nonumber\\
    &+216 k^2-729 \omega^2-459 i \omega+108\big)\nonumber\\
    &-12 k^2\big(64 k^6 \omega-64 k^4 \omega^3+128 i k^6-336 i k^4 \omega^2+72 i k^2 \omega^4\nonumber\\
    &+548 k^4 \omega-471 k^2 \omega^3+135 \omega^5+288 i k^4-978 i k^2 \omega^2+648 i \omega^4\nonumber\\
    &+831 k^2 \omega-1242 \omega^3+252 i k^2-1188 i \omega^2+567 \omega+108 i\big)L\nonumber\\
    &-18 k (k-\omega-i) (k+\omega+i)\big(36 i k^4 \omega-12 i k^2 \omega^3-40 k^4+89 k^2 \omega^2\nonumber\\
    &-45 \omega^4+137 i k^2 \omega-171 i \omega^3-60 k^2+243 \omega^2+153 i \omega-36\big)L^2\nonumber\\
    &+27 (k-\omega-i)^3 (k+\omega+i)^3 (5 \omega+4 i)L^3\Big].
\end{align}
\item \textit{Helicity $2$.}
\begin{align}
    G_{ST}^{x,xz,xx}-G_{ST}^{x,xz,yy}&=\frac{3}{8 k^5}\Big[2 k \omega (\omega+i) (5 k^2-3 \omega^2-6 i \omega+3)\nonumber\\
    &-3 \omega (-k+\omega+i)^2 (k+\omega+i)^2 L\Big],\\
    G_{ST}^{x,tx,xx}-G_{ST}^{x,tx,yy}&=\frac{3}{40 k^6}\Big[2 k \omega\big(8 k^4-50 i k^2 \omega+25 k^2-90 \omega^2-60 i \omega+15\nonumber\\
    &-25 k^2 \omega^2+15 \omega^4+60 i \omega^3\big)\nonumber\\
    &+15 \omega (\omega+i) (-k+\omega+i)^2 (k+\omega+i)^2 L\Big].
\end{align}
The corresponding components of $G_{JS}$ vanish, since this background only connects operators of the same helicity and $J^\mu$ has no helicity-$2$ component.
\end{itemize}
\medskip\noindent\textbf{Background $\mu_{0,xy}$.} All components follow from those above, where the subscript labels the background. For the thermospin correlators
\begin{align}
    G_{ST}^{t,xy,tt}\big|_{xy}&=G_{ST}^{t,tz,tt}\big|_{tz},\nonumber\\
    G_{ST}^{t,tx,ty}\big|_{xy}&=-G_{ST}^{t,xz,tx}\big|_{tz},\nonumber\\
    G_{ST}^{x,tx,xy}\big|_{xy}&=-\frac{1}{2}\left(G_{ST}^{x,xz,xx}-G_{ST}^{x,xz,yy}\right)\big|_{tz},\nonumber\\
    G_{ST}^{x,xz,xy}\big|_{xy}&=-\frac{1}{2}\left(G_{ST}^{x,tx,xx}-G_{ST}^{x,tx,yy}\right)\big|_{tz}.
\end{align}
and for the electrospin correlators
\begin{align}
    G_{JS}^{t,t,xy}\big|_{xy}&=G_{JS}^{t,t,tz}\big|_{tz},\nonumber\\
    G_{JS}^{x,t,ty}\big|_{xy}&=G_{JS}^{x,t,xz}\big|_{tz},\nonumber\\
    G_{JS}^{x,t,yz}\big|_{xy}&=G_{JS}^{x,t,tx}\big|_{tz}.
\end{align}
%************************
%************************
\subsection{Helicity-\texorpdfstring{$1$}{} backgrounds \texorpdfstring{$\mu_{0,tx}$}{} and \texorpdfstring{$\mu_{0,xz}$}{}}
%************************
%************************
These are the two backgrounds of helicity $1$, namely those with one index transverse to $k^\mu$. We give the correlators for $\mu_{0,tx}$ explicitly and then relate those for $\mu_{0,xz}$ to them.

\medskip\noindent\textbf{Background $\mu_{0,tx}$.}

\begin{itemize}
\item \textit{Helicity $0$.}
\begin{align}
    G_{ST}^{t,tz,tx}&=\frac{12}{D_{\rm diff}^2}\Big[2 k^3 \omega (2 k^2-3 \omega^2-6 i \omega+3)+3 k^2 \omega (\omega+i) (k-\omega-i) (k+\omega+i)L\Big],\\
    G_{ST}^{t,xy,ty}&=\frac{3}{D_{\rm diff}}\Big[2 k (2 k^2-3 \omega^2-6 i \omega+3)+3 (\omega+i) (k-\omega-i) (k+\omega+i)L\Big],\\
    G_{JS}^{x,t,tz}&=\frac{1}{4 k D_{\rm diff}^2}\Big[4 k^2 \omega (8 k^2-3 i \omega+3) (2 k^2-3 \omega^2-6 i \omega+3)\nonumber\\
    &+12 k \omega (k-\omega-i) (k+\omega+i) (4 k^2 \omega+5 i k^2-3 i \omega^2+6 \omega+3 i)L\nonumber\\
    &+9 i \omega (\omega+i) (-k+\omega+i)^2 (k+\omega+i)^2L^2\Big],\\
    G_{JS}^{y,t,xy}&=\frac{1}{D_{\rm diff}}\Big[2 k (2 k^2-3 \omega^2-6 i \omega+3)+3 (k-\omega-i) (\omega+i) (k+\omega+i)L\Big].
\end{align}
\item \textit{Helicity $1$.}
\begin{align}
    G_{ST}^{t,tx,tt}&=\frac{-6}{D_+D_- D_{\rm snd}}\Big[8 k^3\big(32 k^6+108 i k^4 \omega+24 k^4-9 i k^2 \omega+18 k^2+27 i \omega\nonumber\\
    &+12 k^4 \omega^2+9 i k^2 \omega^3-108 k^2 \omega^2-27 i \omega^3+54 \omega^2\big)\nonumber\\
    &+4 k^2\big(80 i k^6-162 k^4 \omega+84 i k^4+45 k^2 \omega+54 i k^2-81 \omega\nonumber\\
    &+12 k^6 \omega+150 i k^4 \omega^2-243 k^2 \omega^3-216 i k^2 \omega^2+243 \omega^3+243 i \omega^2\nonumber\\
    &+12 k^4 \omega^3+18 i k^2 \omega^4-81 i \omega^4\big)L\nonumber\\
    &+6 k\big(-22 k^6+3 i k^4 \omega-32 k^4+21 i k^2 \omega-18 k^2-27 i \omega\nonumber\\
    &+7 i k^6 \omega-30 k^4 \omega^2-72 i k^2 \omega^3+30 k^2 \omega^2+162 i \omega^3-108 \omega^2\nonumber\\
    &+10 i k^4 \omega^3+3 i k^2 \omega^5-48 k^2 \omega^4-27 i \omega^5+108 \omega^4\big)L^2\nonumber\\
    &-9 (k-\omega-i)^2 (k+\omega+i)^2 (k^2 \omega+2 i k^2+3 i \omega^2-3 \omega)L^3\Big],\\
    G_{ST}^{t,tx,xx}-G_{ST}^{t,tx,yy}&=\frac{-3}{k^2 D_+D_-}\Big[4 k^2 \omega (\omega+i) (4 k^2+3 i \omega-3) (5 k^2-3 \omega^2-6 i \omega+3)\nonumber\\
    &-12 k \omega\big(2 k^6+5 k^4+4 i k^2 \omega-2 k^2+15 i \omega-3\nonumber\\
    &-4 k^4 \omega^2-9 i k^4 \omega+4 i k^2 \omega^3-15 \omega^4-30 i \omega^3+30 \omega^2\nonumber\\
    &+2 k^2 \omega^4+3 i \omega^5\big)L\nonumber\\
    &+9 \omega (-k-i \omega+1) (-k+\omega+i)^2 (i k+\omega+i) (k+\omega+i)^2 L^2\Big],\\
    G_{ST}^{t,xz,tt}&=\frac{9}{D_+D_- D_{\rm snd}}\Big[8 k^4 \omega (16 k^4+12 i k^2 \omega+24 k^2-9 \omega^2-18 i \omega+9)\nonumber\\
    &+4 k^3 \omega\big(16 k^4 \omega+44 i k^4+42 k^2 \omega+66 i k^2+81 \omega+27 i\nonumber\\
    &+24 i k^2 \omega^2-27 \omega^3-81 i \omega^2\big)L\nonumber\\
    &+2 k^2 \omega\big(28 i k^4 \omega-37 k^4+108 i k^2 \omega-60 k^2+108 i \omega-27\nonumber\\
    &+12 i k^2 \omega^3+36 k^2 \omega^2-27 \omega^4-108 i \omega^3+162 \omega^2\big)L^2\nonumber\\
    &-9 k \omega (\omega+i) (k-\omega-i)^2 (k+\omega+i)^2 L^3\Big],\\
    G_{ST}^{t,xz,xx}-G_{ST}^{t,xz,yy}&=\frac{-18 i}{k D_+D_-}\Big[4 k^2 \omega (\omega+i) (5 k^2-3 \omega^2-6 i \omega+3)\nonumber\\
    &-2 k \omega (k^2-3 \omega^2-6 i \omega+3) (3 k^2-2 \omega^2-4 i \omega+2)L\nonumber\\
    &-3 \omega (\omega+i) (-k+\omega+i)^2 (k+\omega+i)^2 L^2\Big],\\
    G_{JS}^{t,t,tx}&=\frac{1}{2 D_+D_- D_{\rm snd}}\Big[-8 k^3\big(64 k^6+48 k^4 \omega^2+156 i k^4 \omega+72 i k^2 \omega^3\nonumber\\
    &+48 k^4-108 k^2 \omega^2-27 \omega^4-72 i k^2 \omega-81 i \omega^3+36 k^2+81 \omega^2+27 i \omega\big)\nonumber\\
    &-4 k^2\big(48 k^6 \omega+48 k^4 \omega^3+160 i k^6+324 i k^4 \omega^2+144 i k^2 \omega^4\nonumber\\
    &-144 k^4 \omega-342 k^2 \omega^3-81 \omega^5+168 i k^4-360 i k^2 \omega^2-324 i \omega^4\nonumber\\
    &+270 k^2 \omega+486 \omega^3+108 i k^2+324 i \omega^2-81 \omega\big)L\nonumber\\
    &-6 k\big(28 i k^6 \omega+40 i k^4 \omega^3+24 i k^2 \omega^5-44 k^6-37 k^4 \omega^2-72 k^2 \omega^4\nonumber\\
    &-27 \omega^6+67 i k^4 \omega-108 i k^2 \omega^3-135 i \omega^5-64 k^4+132 k^2 \omega^2\nonumber\\
    &+270 \omega^4+108 i k^2 \omega+270 i \omega^3-36 k^2-135 \omega^2-27 i \omega\big)L^2\nonumber\\
    &+9 (k-\omega-i)^2 (\omega+i) (k+\omega+i)^2 (4 k^2+3 \omega^2+3 i \omega)L^3\Big],\\
    G_{JS}^{t,t,xz}&=\frac{3}{4 D_+D_- D_{\rm snd}}\Big[8 k^4 \omega (64 k^4+84 i k^2 \omega+72 k^2-27 \omega^2-54 i \omega+27)\nonumber\\
    &+4 k^3 \omega\big(64 k^4 \omega+164 i k^4+168 i k^2 \omega^2+30 k^2 \omega-81 \omega^3+198 i k^2\nonumber\\
    &-243 i \omega^2+243 \omega+81 i\big)L\nonumber\\
    &+2 k^2 \omega\big(100 i k^4 \omega+84 i k^2 \omega^3-127 k^4+12 k^2 \omega^2-81 \omega^4+276 i k^2 \omega\nonumber\\
    &-324 i \omega^3-180 k^2+486 \omega^2+324 i \omega-81\big)L^2\nonumber\\
    &-27 k \omega (k-\omega-i)^2 (\omega+i) (k+\omega+i)^2L^3\Big].
\end{align}
\item \textit{Helicity $2$.}
\begin{align}
    G_{ST}^{x,xz,tx}&=\frac{3}{2 k D_{\rm diff}^2}\Big[4 k^2 \omega (4 k^2-3 i \omega+3) (2 k^2-3 \omega^2-6 i \omega+3)\nonumber\\
    &+12 k \omega (k-\omega-i) (k+\omega+i) (2 k^2 \omega+3 i k^2-3 i \omega^2+6 \omega+3 i)L\nonumber\\
    &+9 i \omega (\omega+i) (-k+\omega+i)^2 (k+\omega+i)^2 L^2\Big],\\
    G_{ST}^{y,tx,ty}&=\frac{-3}{20 k^2 D_{\rm diff}}\Big[2 k\big(32 k^4-35 k^2 \omega^2-83 i k^2 \omega+48 k^2+45 \omega^2+15 i \omega\nonumber\\
    &-15 \omega^4-45 i \omega^3\big)\nonumber\\
    &+3 (k-\omega-i) (k+\omega+i) (15 k^2 \omega+16 i k^2+5 \omega^3+10 i \omega^2-5 \omega)L\Big],\\
    G_{ST}^{y,ty,tx}&=\frac{3}{20 k^2 D_{\rm diff}^2}\Big[4 k^2\big(16 k^6-58 i k^4 \omega+48 k^4-57 i k^2 \omega+36 k^2+45 i \omega\nonumber\\
    &-50 k^4 \omega^2+45 i k^2 \omega^3-36 k^2 \omega^2-180 \omega^4-270 i \omega^3+180 \omega^2\nonumber\\
    &+30 k^2 \omega^4+45 i \omega^5\big)\nonumber\\
    &+12 k (k-\omega-i) (k+\omega+i)\big(5 k^4 \omega+8 i k^4+17 k^2 \omega+12 i k^2+45 i \omega^2-15 \omega\nonumber\\
    &-5 k^2 \omega^3-10 i k^2 \omega^2-15 i \omega^4+45 \omega^3\big)L\nonumber\\
    &+9 i (k-\omega-i)^2 (k+\omega+i)^2 (5 k^2 \omega+4 i k^2+5 \omega^3+10 i \omega^2-5 \omega)L^2\Big],\\
    G_{JS}^{x,x,tx}&=\frac{1}{64 k^5 D_{\rm diff}^2}\Big[-8 k^3 \omega (8 k^2-3 i \omega+3)\big(6 k^4 \omega-18 k^2 \omega^3-2 i k^4\nonumber\\
    &-39 i k^2 \omega^2+9 i \omega^4+24 k^2 \omega-36 \omega^3+3 i k^2-54 i \omega^2+36 \omega+9 i\big)\nonumber\\
    &-12 k^2 \omega (k-\omega-i) (k+\omega+i)\big(16 k^6+48 k^4 \omega^2+32 i k^4 \omega-84 i k^2 \omega^3\nonumber\\
    &+24 k^4+213 k^2 \omega^2-27 \omega^4+174 i k^2 \omega-108 i \omega^3-45 k^2+162 \omega^2+108 i \omega-27\big)L\nonumber\\
    &-18 k \omega (k-\omega-i)^2 (k+\omega+i)^2\big(10 i k^4+14 i k^2 \omega^2-17 k^2 \omega+9 \omega^3\nonumber\\
    &-3 i k^2+27 i \omega^2-27 \omega-9 i\big)L^2\nonumber\\
    &-27 \omega (-k+\omega+i)^3 (-i k+\omega+i) (i k+\omega+i) (k+\omega+i)^3L^3\Big],\\
    G_{JS}^{x,x,xz}&=\frac{1}{32 k^4 D_{\rm diff}^2}\Big[8 k^3 \omega (4 k^2-3 i \omega+3) (8 k^2-3 i \omega+3) (2 k^2-3 \omega^2-6 i \omega+3)\nonumber\\
    &+12 k^2 \omega (k-\omega-i) (k+\omega+i)\big(32 k^4 \omega+56 i k^4-72 i k^2 \omega^2+156 k^2 \omega\nonumber\\
    &-27 \omega^3+84 i k^2-81 i \omega^2+81 \omega+27 i\big)L\nonumber\\
    &+18 k \omega (k-\omega-i)^2 (k+\omega+i)^2 (12 i k^2 \omega-14 k^2+9 \omega^2+18 i \omega-9)L^2\nonumber\\
    &+27 \omega (\omega+i) (-k+\omega+i)^3 (k+\omega+i)^3L^3\Big].
\end{align}
The components with the number current along $y$ follow from
\begin{align}
    G_{JS}^{y,y,tx}&=G_{JS}^{x,x,tx}+\frac{\omega}{2k}G_{JS}^{x,t,tz}-\frac{1}{2}G_{JS}^{y,t,xy}+\frac{1}{2},\nonumber\\
    G_{JS}^{y,y,xz}&=G_{JS}^{x,x,xz}-\frac{1}{2}G_{JS}^{x,t,tz}+\frac{\omega}{2k}G_{JS}^{y,t,xy}.
\end{align}
\end{itemize}
\medskip\noindent\textbf{Background $\mu_{0,xz}$.} All components follow from those above. For the thermospin correlators
\begin{align}
    G_{ST}^{t,tz,tx}\big|_{xz}&=-G_{ST}^{t,xy,ty}\big|_{tx},\nonumber\\
    G_{ST}^{t,xy,ty}\big|_{xz}&=-G_{ST}^{t,tz,tx}\big|_{tx},\nonumber\\
    G_{ST}^{t,tx,tt}\big|_{xz}&=G_{ST}^{t,xz,tt}\big|_{tx},\nonumber\\
    \left(G_{ST}^{t,tx,xx}-G_{ST}^{t,tx,yy}\right)\big|_{xz}&=-\left(G_{ST}^{t,xz,xx}-G_{ST}^{t,xz,yy}\right)\big|_{tx},\nonumber\\
    G_{ST}^{x,xz,tx}\big|_{xz}&=G_{ST}^{y,tx,ty}\big|_{tx},\nonumber\\
    G_{ST}^{x,yz,ty}\big|_{xz}&=-G_{ST}^{y,ty,tx}\big|_{tx}.
\end{align}
and for the electrospin correlators
\begin{align}
    G_{JS}^{x,t,tz}\big|_{xz}&=-G_{JS}^{y,t,xy}\big|_{tx},\nonumber\\
    G_{JS}^{y,t,xy}\big|_{xz}&=-G_{JS}^{x,t,tz}\big|_{tx},\nonumber\\
    G_{JS}^{t,t,tx}\big|_{xz}&=G_{JS}^{t,t,xz}\big|_{tx},\nonumber\\
    G_{JS}^{t,t,xz}\big|_{xz}&=G_{JS}^{t,t,tx}\big|_{tx},\nonumber\\
    G_{JS}^{x,x,tx}\big|_{xz}&=G_{JS}^{y,y,xz}\big|_{tx},\nonumber\\
    G_{JS}^{x,x,xz}\big|_{xz}&=G_{JS}^{y,y,tx}\big|_{tx}.
\end{align}
The $y$ components follow from $x\to y$.
 
%************************
%************************
\bibliography{bib}
\bibliographystyle{jhep}
\end{document}

%% file: periodic-table.tex
 % Picture table of analytic structures (Table \ref{tab:periodic}); included from main4.tex with \input{periodic-table}
\begin{table}[htb]
    \centering
    \resizebox{\columnwidth}{!}{%
    \begin{tabular}{c|c|c|c|c|c|c|c|c|c|}
         &
       \multicolumn{3}{c|}{$\langle SS \rangle$}
         &
       \multicolumn{3}{c|}{$\langle ST \rangle$}
         &
       \multicolumn{3}{c|}{$\langle JS \rangle$}
       \\
       \hline
         helicity & scalar & vector & tensor
          & scalar & vector & tensor
          & scalar & vector & tensor
         \\
         \hline
$T\neq 0$ &
\begin{tikzpicture}
\draw[ gray, thick] (-0.75,0)--(0.75,0);
\draw[decorate,decoration={zigzag,segment length=4pt}](-0.5,-0.5) -- (0.5,-0.5);
\draw[ gray, thick] (0,-1.08)--(0,0.2);
\foreach \Point in {(0.0,-0.2)}{
    \node at \Point {\textbullet};
}
\end{tikzpicture}
&
\begin{tikzpicture}
\draw[ gray, thick] (-0.75,0)--(0.75,0);
\draw[decorate,decoration={zigzag,segment length=4pt}](-0.5,-0.5) -- (0.5,-0.5);
\draw[ gray, thick] (0,-1.08)--(0,0.2);
\draw[thick, fill=white] (-0.22,-0.2) circle (0.07);
\draw[thick, fill=white] (0.22,-0.2) circle (0.07);
\end{tikzpicture}
&
\begin{tikzpicture}
\draw[ gray, thick] (-0.75,0)--(0.75,0);
\draw[decorate,decoration={zigzag,segment length=4pt}](-0.5,-0.5) -- (0.5,-0.5);
\draw[ gray, thick] (0,-1.08)--(0,0.2);
\end{tikzpicture}
&
\begin{tikzpicture}
\path (-0.75,-1.08) rectangle (0.75,0.2);
\node at (0,-0.44) {---};
\end{tikzpicture}
&
\begin{tikzpicture}
\path (-0.75,-1.08) rectangle (0.75,0.2);
\node at (0,-0.44) {---};
\end{tikzpicture}
&
\begin{tikzpicture}
\path (-0.75,-1.08) rectangle (0.75,0.2);
\node at (0,-0.44) {---};
\end{tikzpicture}
&
\begin{tikzpicture}
\path (-0.75,-1.08) rectangle (0.75,0.2);
\node at (0,-0.44) {---};
\end{tikzpicture}
&
\begin{tikzpicture}
\path (-0.75,-1.08) rectangle (0.75,0.2);
\node at (0,-0.44) {---};
\end{tikzpicture}
&
\begin{tikzpicture}
\path (-0.75,-1.08) rectangle (0.75,0.2);
\node at (0,-0.44) {---};
\end{tikzpicture}
\\
\hline
$T,\mu_0^{tz},\mu_0^{xy}\neq0$ &
\begin{tikzpicture}
\draw[ gray, thick] (-0.75,0)--(0.75,0);
\draw[decorate,decoration={zigzag,segment length=4pt}](-0.5,-0.5) -- (0.5,-0.5);
\draw[ gray, thick] (0,-1.08)--(0,0.2);
\foreach \Point in {(0.0,-0.2)}{
    \node at \Point {\textbullet};
}
\end{tikzpicture}
&
\begin{tikzpicture}
\draw[ gray, thick] (-0.75,0)--(0.75,0);
\draw[decorate,decoration={zigzag,segment length=4pt}](-0.5,-0.5) -- (0.5,-0.5);
\draw[ gray, thick] (0,-1.08)--(0,0.2);
\draw[thick, fill=white] (-0.22,-0.2) circle (0.07);
\draw[thick, fill=white] (0.22,-0.2) circle (0.07);
\end{tikzpicture}
&
\begin{tikzpicture}
\draw[ gray, thick] (-0.75,0)--(0.75,0);
\draw[decorate,decoration={zigzag,segment length=4pt}](-0.5,-0.5) -- (0.5,-0.5);
\draw[ gray, thick] (0,-1.08)--(0,0.2);
\end{tikzpicture}
&
\begin{tikzpicture}
\draw[ gray, thick] (-0.75,0)--(0.75,0);
\draw[decorate,decoration={zigzag,segment length=4pt}](-0.5,-0.5) -- (0.5,-0.5);
\draw[ gray, thick] (0,-1.08)--(0,0.2);
\foreach \Point in {(0.0,-0.2), (-0.44,-0.2), (0.44,-0.2)}{
    \node at \Point {\textbullet};
}
\end{tikzpicture}
&
\begin{tikzpicture}
\draw[ gray, thick] (-0.75,0)--(0.75,0);
\draw[decorate,decoration={zigzag,segment length=4pt}](-0.5,-0.5) -- (0.5,-0.5);
\draw[ gray, thick] (0,-1.08)--(0,0.2);
\foreach \Point in {(0.0,-0.2)}{
    \node at \Point {\textbullet};
}
\draw[thick, fill=white] (-0.22,-0.2) circle (0.07);
\draw[thick, fill=white] (0.22,-0.2) circle (0.07);
\end{tikzpicture}
&
\begin{tikzpicture}
\draw[ gray, thick] (-0.75,0)--(0.75,0);
\draw[decorate,decoration={zigzag,segment length=4pt}](-0.5,-0.5) -- (0.5,-0.5);
\draw[ gray, thick] (0,-1.08)--(0,0.2);
\end{tikzpicture}
&
\begin{tikzpicture}
\draw[ gray, thick] (-0.75,0)--(0.75,0);
\draw[decorate,decoration={zigzag,segment length=4pt}](-0.5,-0.5) -- (0.5,-0.5);
\draw[ gray, thick] (0,-1.08)--(0,0.2);
\foreach \Point in {(0.0,-0.2), (-0.44,-0.2), (0.44,-0.2)}{
    \node at \Point {\textbullet};
}
\end{tikzpicture}
&
\begin{tikzpicture}
\draw[ gray, thick] (-0.75,0)--(0.75,0);
\draw[decorate,decoration={zigzag,segment length=4pt}](-0.5,-0.5) -- (0.5,-0.5);
\draw[ gray, thick] (0,-1.08)--(0,0.2);
\foreach \Point in {(0.0,-0.2)}{
    \node at \Point {\textbullet};
}
\draw[thick, fill=white] (-0.22,-0.2) circle (0.07);
\draw[thick, fill=white] (0.22,-0.2) circle (0.07);
\end{tikzpicture}
&
\begin{tikzpicture}
\path (-0.75,-1.08) rectangle (0.75,0.2);
\node at (0,-0.44) {---};
\end{tikzpicture}
\\
\hline
$T,\mu_0^{tx},\mu_0^{xz}\neq0$ &
\begin{tikzpicture}
\draw[ gray, thick] (-0.75,0)--(0.75,0);
\draw[decorate,decoration={zigzag,segment length=4pt}](-0.5,-0.5) -- (0.5,-0.5);
\draw[ gray, thick] (0,-1.08)--(0,0.2);
\foreach \Point in {(0.0,-0.2)}{
    \node at \Point {\textbullet};
}
\end{tikzpicture}
&
\begin{tikzpicture}
\draw[ gray, thick] (-0.75,0)--(0.75,0);
\draw[decorate,decoration={zigzag,segment length=4pt}](-0.5,-0.5) -- (0.5,-0.5);
\draw[ gray, thick] (0,-1.08)--(0,0.2);
\draw[thick, fill=white] (-0.22,-0.2) circle (0.07);
\draw[thick, fill=white] (0.22,-0.2) circle (0.07);
\end{tikzpicture}
&
\begin{tikzpicture}
\draw[ gray, thick] (-0.75,0)--(0.75,0);
\draw[decorate,decoration={zigzag,segment length=4pt}](-0.5,-0.5) -- (0.5,-0.5);
\draw[ gray, thick] (0,-1.08)--(0,0.2);
\end{tikzpicture}
&
\begin{tikzpicture}
\draw[ gray, thick] (-0.75,0)--(0.75,0);
\draw[decorate,decoration={zigzag,segment length=4pt}](-0.5,-0.5) -- (0.5,-0.5);
\draw[ gray, thick] (0,-1.08)--(0,0.2);
\foreach \Point in {(0.0,-0.2)}{
    \node at \Point {\textbullet};
}
\end{tikzpicture}
&
\begin{tikzpicture}
\draw[ gray, thick] (-0.75,0)--(0.75,0);
\draw[decorate,decoration={zigzag,segment length=4pt}](-0.5,-0.5) -- (0.5,-0.5);
\draw[ gray, thick] (0,-1.08)--(0,0.2);
\foreach \Point in {(-0.44,-0.2), (0.44,-0.2)}{
    \node at \Point {\textbullet};
}
\draw[thick, fill=white] (-0.22,-0.2) circle (0.07);
\draw[thick, fill=white] (0.22,-0.2) circle (0.07);
\end{tikzpicture}
&
\begin{tikzpicture}
\draw[ gray, thick] (-0.75,0)--(0.75,0);
\draw[decorate,decoration={zigzag,segment length=4pt}](-0.5,-0.5) -- (0.5,-0.5);
\draw[ gray, thick] (0,-1.08)--(0,0.2);
\foreach \Point in {(0.0,-0.2)}{
    \node at \Point {\textbullet};
}
\end{tikzpicture}
&
\begin{tikzpicture}
\draw[ gray, thick] (-0.75,0)--(0.75,0);
\draw[decorate,decoration={zigzag,segment length=4pt}](-0.5,-0.5) -- (0.5,-0.5);
\draw[ gray, thick] (0,-1.08)--(0,0.2);
\foreach \Point in {(0.0,-0.2)}{
    \node at \Point {\textbullet};
}
\end{tikzpicture}
&
\begin{tikzpicture}
\draw[ gray, thick] (-0.75,0)--(0.75,0);
\draw[decorate,decoration={zigzag,segment length=4pt}](-0.5,-0.5) -- (0.5,-0.5);
\draw[ gray, thick] (0,-1.08)--(0,0.2);
\foreach \Point in {(-0.44,-0.2), (0.44,-0.2)}{
    \node at \Point {\textbullet};
}
\draw[thick, fill=white] (-0.22,-0.2) circle (0.07);
\draw[thick, fill=white] (0.22,-0.2) circle (0.07);
\end{tikzpicture}
&
\begin{tikzpicture}
\draw[ gray, thick] (-0.75,0)--(0.75,0);
\draw[decorate,decoration={zigzag,segment length=4pt}](-0.5,-0.5) -- (0.5,-0.5);
\draw[ gray, thick] (0,-1.08)--(0,0.2);
\foreach \Point in {(0.0,-0.2)}{
    \node at \Point {\textbullet};
}
\end{tikzpicture}
\\
\hline
    \end{tabular}
    }
    \caption{Sketch of the analytic structure of the conserved operators, namely of the spin current $S^{\lambda,\mu\nu}$, the energy momentum tensor $T^{\mu\nu}$, and the number current $J^\mu$, in the complex frequency plane for a massless gas in the relaxation time approximation in $3+1$ dimensions, following the `periodic table' in \cite{Bajec:2024jez}. The squiggly line is the logarithmic branch cut and the symbols are the hydrodynamic poles. A filled point on the imaginary axis is a diffusive pole, a pair of filled points is sound and a pair of hollow points is the spin waves. A dash means that the correlator vanishes. First row: no background spin potential. For non-zero linearized spin potential, we choose the direction of the spatial momentum in the $z$-direction. Second row: background $\mu_0^{tz}$ or $\mu_0^{xy}$, where both operators have the same helicity. Third row: background $\mu_0^{tx}$ or $\mu_0^{xz}$, where the helicities of the two operators differ by one and, for $\langle ST\rangle$ and $\langle JS\rangle$, the column gives the helicity of $S^{\lambda,\mu\nu}$. The entries for $\langle TT\rangle$, $\langle JJ\rangle$ and $\langle JT\rangle$ are not modified at this order in the spin potential and can be found in \cite{Romatschke:2015gic,Bajec:2024jez}.}
    \label{tab:periodic}
\end{table}